\documentclass[5p,times,twocolumn,authoryear]{elsarticle}

\biboptions{authoryear,round}

\usepackage{amsmath}
\usepackage{amssymb}
\usepackage{amsfonts}
\usepackage{amsthm}
\usepackage{mathtools}
\usepackage{bm}
\usepackage{mathrsfs}

\usepackage{graphicx}
\usepackage{float}
\usepackage{placeins}

\newcommand{\R}{\mathbb{R}}

\newcommand{\E}{\mathbb{E}}

\newcommand{\Lip}{\operatorname{Lip}}

\usepackage{graphicx}
\usepackage{float}
\usepackage{caption}
\usepackage{subcaption}
\usepackage{booktabs}
\usepackage{array}
\usepackage{multirow}

\graphicspath{{figures/}}

\usepackage{algorithm}
\usepackage{algorithmic}

\usepackage{url}

\usepackage{xcolor}
\usepackage{enumitem}

\usepackage[
    colorlinks=true,
    linkcolor=blue,
    citecolor=blue,
    urlcolor=blue
]{hyperref}

\theoremstyle{plain}

\newtheorem{theorem}{Theorem}
\newtheorem{lemma}{Lemma}
\newtheorem{proposition}{Proposition}
\newtheorem{corollary}{Corollary}

\theoremstyle{definition}

\newtheorem{assumption}{Assumption}
\newtheorem{definition}{Definition}

\theoremstyle{remark}

\newtheorem{remark}{Remark}

\begin{document}

\begin{frontmatter}

% ============================================================
% TITLE
% ============================================================

\title{Neural Control of Nonlinear Systems with Guaranteed 
Stability via Direct Parameterization and Lipschitz Bound}

% ============================================================
% AUTHORS
% ============================================================

\author[aff1]{Tien Dat Vu}
\ead{dat.vuv@hcmut.edu.vn}

\author[aff1]{Phuong Tung Pham}
\ead{pptung@hcmut.edu.vn}

\author[aff1]{Quoc Chi Nguyen\corref{cor1}}
\ead{nqchi@hcmut.edu.vn}

\cortext[cor1]{Corresponding author: Quoc Chi Nguyen}

% ============================================================
% AFFILIATIONS
% ============================================================

\address[aff1]{
    Faculty of Mechanical Engineering,
    Ho Chi Minh City University of Technology (HCMUT),
    Vietnam National University Ho Chi Minh City,
    Vietnam
}

% ============================================================
% ABSTRACT
% ============================================================

\begin{abstract}
In this study, we address a challenging question in 
learning-based control: how to employ a neural controller 
for nonlinear systems while still guaranteeing 
stability of the system. This study introduces an entirely 
new training approach for feedforward neural networks, 
which can be applied to various training techniques in 
machine learning, such as reinforcement learning, 
imitation learning, and several classes of supervised and 
unsupervised learning in general.  The employed architecture consists of a baseline 
controller that ensures the stability of the nominal 
system, although its control performance is not 
sufficiently high. A neural correction signal is added 
to improve the control performance. However, the neural 
network cannot be trained freely, but must be subject 
to the stability conditions of the nonlinear system, 
which constitute physics-based constraints. A greater challenge arises from the fact that training 
under constraints is not a straightforward problem in 
machine learning. We overcome this challenge by 
parameterizing the neural network weights as functions 
of free variables, such that regardless of how these 
free variables change, the entire network always 
satisfies the prescribed constraints. In other words, 
we develop a new methodology that starts from prescribed 
conditions and redesigns the neural network such that 
its evolution throughout the learning process inherently 
satisfies these conditions. A nonlinear example is 
presented to validate the performance of the neural 
controller.
\end{abstract}

% ============================================================
% KEYWORDS
% ============================================================


\end{frontmatter}

\section{Introduction}
\label{sec:introduction}

Learning-based control has emerged as a promising paradigm 
for improving the performance of dynamical systems by 
exploiting the expressive power of neural networks and the 
optimization capabilities of machine learning 
\citep{sutton2018reinforcement,berkenkamp2017safe,
furieri2022sls,manchester2026review}. 
In particular, reinforcement learning, imitation learning, 
and model-based learning provide systematic approaches to 
constructing feedback policies for complex dynamical systems 
\citep{sutton2018reinforcement,ross2011dagger,
berkenkamp2017safe,hertneck2018learning,
manchester2026review}. 
Despite their potential, incorporating neural networks 
into feedback control systems introduces a fundamental 
challenge: high approximation accuracy or satisfactory 
training performance does not necessarily imply 
closed-loop stability 
\citep{yin2022stability,yin2021imitation,
takase2022spectral,junnarkar2024margins}. 
This issue becomes particularly critical for nonlinear 
dynamical systems, where the interaction between the plant 
dynamics and the learned feedback policy may generate 
undesirable behaviors outside the training domain 
\citep{khalil2002nonlinear,berkenkamp2017safe,
yin2022stability,furieri2022sls}. 
Consequently, a central question in learning-based control 
is how to exploit the performance benefits of neural 
feedback while providing rigorous stability guarantees 
throughout the learning process 
\citep{wang2021yoularen,furieri2022sls,
takase2022spectral,manchester2026review}.

From a control-theoretic perspective, stability can be 
established through Lyapunov theory, dissipativity, 
integral quadratic constraints, and contraction analysis 
\citep{khalil2002nonlinear,sontag1998mathematical,
megretski1997iqc,lohmiller1998contraction,
forni2014differential,bullo2024contraction}. 
However, directly incorporating these conditions into 
neural network training generally leads to constrained 
and potentially nonconvex optimization problems 
\citep{yin2021imitation,gu2022recurrent,
pauli2022training,pauli2022semidefinite}. 
Moreover, stability conditions imposed only at finitely 
many sampled states do not generally establish global 
stability \citep{khalil2002nonlinear,
yin2022stability,berkenkamp2017safe}. 
An alternative strategy is to incorporate the required 
mathematical properties directly into the neural network 
parameterization, such that the resulting feedback 
policies satisfy the prescribed conditions independently 
of the values of their trainable parameters 
\citep{revay2020contracting,revay2024ren,
wang2023direct,wang2024monotone,
wang2021yoularen,barbara2025r2dn,
pauli2026lipkernel}.

Motivated by this perspective, this paper considers a 
control architecture consisting of a nominal stabilizing 
controller and a feedforward neural correction designed 
to improve closed-loop performance, following the broader 
principle of stability-preserving policy learning 
\citep{wang2021yoularen,furieri2022sls,
barbara2023contracting,barbara2025react}. 
Rather than imposing stability constraints explicitly 
during training, we derive a system-dependent Lipschitz 
margin from a prescribed Lyapunov function and embed this 
margin into the neural network architecture through direct 
parameterization. The resulting formulation separates 
stability certification from performance optimization, 
allowing the neural correction to be trained using 
unconstrained optimization while preserving global 
asymptotic stability by construction.

% ============================================================
% A. LITERATURE REVIEW
% ============================================================

\noindent\textit{a) Literature Review:}
Existing research on stability-certified neural control 
can be broadly categorized into stability verification, 
constrained neural network synthesis, and stability-preserving 
policy parameterization 
\citep{yin2022stability,yin2021imitation,
gu2022recurrent,wang2021yoularen,
furieri2022sls,manchester2026review}.

Stability verification methods typically analyze a given 
neural feedback policy using established tools from robust 
and nonlinear control 
\citep{megretski1997iqc,boyd1994lmi,
yin2022stability,junnarkar2024margins}. 
\cite{yin2022stability} developed a 
quadratic-constraint framework that combines Lyapunov 
theory with descriptions of neural activation functions 
to establish closed-loop stability and estimate regions 
of attraction. This framework was subsequently extended 
to imitation learning with stability and safety guarantees 
in \cite{yin2021imitation}, where control-theoretic 
constraints are incorporated into the policy learning 
process. Related approaches address the synthesis of 
recurrent neural controllers for partially observed 
systems and the construction of controllers with certified 
closed-loop dissipativity properties 
\citep{gu2022recurrent,junnarkar2022ren,
junnarkar2026dissipativity}. Stability margins of neural 
network controllers have also been investigated in 
\cite{junnarkar2024margins}. These developments demonstrate 
the effectiveness of quadratic constraints and matrix 
inequalities in connecting neural network properties 
with closed-loop stability and robustness 
\citep{yin2022stability,gu2022recurrent,
junnarkar2022ren,junnarkar2026dissipativity,
revay2024ren}.

An important direction in learning-based control is the 
use of Lipschitz continuity to characterize the sensitivity 
of neural feedback policies 
\citep{jin2018smoothness,takase2022spectral,
barbara2024robustrl}. 
\cite{jin2018smoothness} investigated the 
relationship between policy smoothness and stability-certified 
reinforcement learning from a control-theoretic perspective. 
\cite{takase2022spectral} employed spectral 
normalization to regulate neural network sensitivity and 
certify the stability of neural feedback systems. 
Furthermore, the role of Lipschitz-bounded policies in 
robust reinforcement learning has been investigated in 
\cite{barbara2024robustrl}. Related research on learning 
approximate model predictive controllers establishes 
performance and stability guarantees by accounting for 
the approximation errors introduced by learned policies 
\citep{hertneck2018learning,drummond2022bounding}.

In parallel, substantial research has been devoted to 
estimating and controlling the Lipschitz constants of 
deep neural networks 
\citep{virmaux2018lipschitz,fazlyab2019efficient,
gouk2021regularisation,pauli2024general,
wang2023direct}. 
\cite{virmaux2018lipschitz} investigated 
the estimation of neural network Lipschitz constants and 
the limitations of conventional layer-wise bounds. 
\cite{fazlyab2019efficient} developed a 
semidefinite programming framework based on quadratic 
constraints to obtain certified Lipschitz bounds. 
Spectral normalization \citep{miyato2018spectral}, 
Lipschitz-constrained function approximation 
\citep{anil2019sorting,tanielian2021groupsort}, 
and layer-wise norm regularization 
\citep{gouk2021regularisation} provide alternative mechanisms 
for controlling network sensitivity.

From a control-theoretic perspective, 
\cite{pauli2022training,pauli2022semidefinite} developed 
training methodologies that incorporate Lipschitz 
conditions through semidefinite constraints. Subsequent 
developments exploit dissipativity theory to estimate 
Lipschitz constants for convolutional and more general 
neural network architectures 
\citep{pauli2023estimation,pauli2024general}. More recently, 
the LipKernel framework \citep{pauli2026lipkernel} has 
extended direct parameterization to Lipschitz-bounded 
convolutional networks through dissipative layer 
representations.

Of particular relevance to the present work are direct 
parameterization approaches, which incorporate prescribed 
mathematical properties into neural architectures and 
thereby permit unconstrained learning 
\citep{revay2020contracting,revay2024ren,
wang2023direct,wang2024monotone,
barbara2025r2dn,pauli2026lipkernel}. 
\cite{revay2020contracting} introduced 
contracting implicit recurrent neural networks, followed 
by the development of Lipschitz-bounded equilibrium 
networks \citep{revay2020lben} and recurrent equilibrium 
networks \citep{revay2024ren}, providing built-in stability 
and robustness guarantees. 
\cite{wang2023direct} developed a direct parameterization 
of Lipschitz-bounded deep networks using sandwich layers 
and established completeness with respect to an associated 
semidefinite certificate. This perspective was further 
extended to monotone, bi-Lipschitz, and 
Polyak--\L{}ojasiewicz networks in 
\cite{wang2024monotone}, and to scalable contracting and 
Lipschitz recurrent deep architectures in 
\cite{barbara2025r2dn}.

Direct parameterization has also been investigated at 
the feedback policy level 
\citep{wang2021yoularen,furieri2022sls,
barbara2023contracting,barbara2025react}. 
The Youla-REN framework \citep{wang2021yoularen} provides 
stability-preserving nonlinear policy parameterizations 
by combining nonlinear Youla parameterization with 
robust neural architectures. Subsequent work considers 
partially observed nonlinear systems and contracting 
closed-loop dynamics 
\citep{barbara2023contracting,barbara2025react}. 
Alternatively, \cite{furieri2022sls} 
developed a neural system-level synthesis framework for 
learning stabilizing nonlinear feedback policies, while 
compositional port-Hamiltonian parameterizations have 
been investigated for distributed neural control 
\citep{furieri2022distributed}. Recent developments also 
incorporate stability and safety guarantees into neural 
ordinary differential equations for learning-based 
motion planning \citep{liu2026goal}. A comprehensive overview of 
these developments is provided in 
\cite{manchester2026review}.

% ============================================================
% B. GAP SUMMARY
% ============================================================

\noindent\textit{b) Gap Summary:}
The aforementioned literature establishes several 
important foundations for stability-certified learning, 
including the verification of neural feedback policies, 
Lipschitz-constrained neural network training, and direct 
parameterization of stabilizing controllers 
\citep{yin2022stability,pauli2022training,
pauli2022semidefinite,wang2023direct,
wang2021yoularen,furieri2022sls}. 
Nevertheless, the present work focuses on the complementary 
problem of connecting a prescribed Lyapunov certificate 
for a continuous-time nonlinear control-affine system 
directly to the weight parameterization of a conventional 
feedforward neural network, in relation to existing 
Lipschitz-based stability certification and direct 
parameterization approaches 
\citep{takase2022spectral,yin2022stability,
wang2023direct,wang2021yoularen}.

In particular, when a nominal stabilizing controller 
and a Lyapunov function are available, it is desirable 
to determine the largest admissible Lipschitz bound 
for an additive neural correction under which strict 
Lyapunov decrease is guaranteed uniformly over the 
considered feedback class, motivated by existing studies 
on Lipschitz-based stability certification and neural 
controller stability margins 
\citep{jin2018smoothness,takase2022spectral,
junnarkar2024margins}. 
Such a bound should depend explicitly on the nonlinear 
system dynamics, the nominal feedback, and the prescribed 
Lyapunov function, rather than being selected solely as 
an architectural hyperparameter. This system-dependent 
perspective complements existing network-level Lipschitz 
certification and parameterization methods 
\citep{fazlyab2019efficient,pauli2022training,
wang2023direct,pauli2026lipkernel}.

Furthermore, conventional layer-wise spectral norm 
certificates can be enforced by prescribing individual 
Lipschitz bounds for the network layers 
\citep{miyato2018spectral,anil2019sorting,
gouk2021regularisation,takase2022spectral}. 
However, a prescribed bound on the product of layer 
spectral norms does not require a uniform allocation 
among the layers 
\citep{virmaux2018lipschitz,gouk2021regularisation}. 
Fixing these individual bounds in advance may therefore 
exclude weight configurations that satisfy the same global 
product constraint, as follows from the multiplicative 
structure of conventional layer-wise Lipschitz estimates 
\citep{virmaux2018lipschitz,gouk2021regularisation}. 
This motivates a learnable allocation mechanism that 
permits the layer-wise bounds to adapt to the control 
objective while preserving the total multiplicative 
Lipschitz budget.

The remaining question concerns the completeness of 
such a parameterization, a property that has also been 
investigated in existing direct parameterization 
frameworks \citep{wang2023direct,wang2024monotone}. 
Beyond ensuring that arbitrary free parameters generate 
admissible weights, it is desirable to establish that 
every weight configuration satisfying the prescribed 
product constraint can be represented by the proposed 
parameterization. Addressing these questions provides 
a systematic connection between system-dependent 
Lyapunov certification, adaptive Lipschitz allocation, 
and unconstrained neural performance optimization.

% ============================================================
% C. CONTRIBUTIONS
% ============================================================

\noindent\textit{c) Contributions:}
This paper develops a stability-guaranteed learning 
framework for continuous-time nonlinear control-affine 
systems using a nominal stabilizing controller and a 
directly parameterized feedforward neural correction. 
The main contributions are summarized as follows.

\begin{enumerate}

    \item \textit{Tight Lyapunov-induced Lipschitz margin:}
    A system-dependent Lipschitz margin is derived from 
    the nominal closed-loop dynamics and a prescribed 
    Lyapunov function. The tightness of this margin is 
    established by constructing an admissible feedback 
    policy that violates the prescribed Lyapunov decrease 
    condition whenever the Lipschitz budget exceeds 
    the derived margin. The result characterizes the 
    supremal Lipschitz bound for uniform Lyapunov decrease 
    over the considered feedback class.

    \item \textit{Learnable Lipschitz allocation:}
    A logarithmic parameterization is introduced to 
    distribute the prescribed Lipschitz budget among 
    the network layers through unconstrained allocation 
    variables. The individual layer-wise bounds can 
    adapt during training, while their product remains 
    exactly equal to the prescribed global budget. 
    The resulting feasible weight space strictly 
    contains that obtained through uniform layer-wise 
    allocation.

    \item \textit{Complete direct parameterization:}
    A direct weight parameterization is developed to 
    embed the learnable Lipschitz allocation into a 
    conventional feedforward neural network. The 
    parameterization is proven to be surjective onto 
    the product-constrained weight space, thereby 
    introducing no additional restriction within this 
    certified space. An equilibrium-preserving neural 
    correction is further constructed without modifying 
    the Lipschitz constant of the underlying network.

    \item \textit{Stability-guaranteed unconstrained 
    learning:}
    By integrating the Lyapunov-induced margin with 
    the proposed neural parameterization, global 
    asymptotic stability is guaranteed for arbitrary 
    values of the free trainable parameters. Consequently, 
    stability is preserved throughout learning, 
    independently of the convergence of the optimizer. 
    The resulting formulation enables unconstrained 
    performance optimization and is compatible with 
    different learning objectives, including 
    reinforcement learning, imitation learning, and 
    model-based differentiable learning. A nonlinear 
    numerical example is presented to evaluate the 
    performance of the proposed approach.

\end{enumerate}

The remainder of this paper is organized as follows. 
Section~\ref{sec:problem_formulation} introduces the nonlinear control problem and 
derives the Lyapunov-induced Lipschitz margin. Section~\ref{sec:main_results} 
presents the learnable Lipschitz allocation, complete 
direct parameterization, and stability-guaranteed 
unconstrained learning framework. Section~\ref{Simulation} provides 
numerical examples, and Section~5 concludes the paper.

\section{Problem Formulation and Lyapunov-Induced 
Lipschitz Bound}
\label{sec:problem_formulation}

\subsection{Problem Formulation}
\label{subsec:problem_formulation}

Consider the continuous-time nonlinear control-affine system
\begin{equation}
    \dot{x}=f(x)+g(x)u,\qquad x(0)=x_0,
    \label{eq:nonlinear_system}
\end{equation}
where \(x\in\R^n\) and \(u\in\R^m\) denote the state and 
control input, respectively. The mappings 
\(f:\R^n\rightarrow\R^n\) and 
\(g:\R^n\rightarrow\R^{n\times m}\) are assumed to be 
locally Lipschitz continuous, with \(f(0)=0\). Throughout 
this paper, \(\|\cdot\|\) denotes the Euclidean norm for 
vectors, while \(\|\cdot\|_2\) denotes the induced spectral 
norm for matrices.

\begin{definition}[Lipschitz continuity]
A mapping \(N:\R^n\rightarrow\R^m\) is globally Lipschitz 
continuous if there exists a finite constant 
\(\Gamma\geq 0\) such that
\begin{equation}
    \|N(x)-N(y)\|\leq\Gamma\|x-y\|,
    \quad \forall x,y\in\R^n.
    \label{eq:lipschitz_definition}
\end{equation}
Its smallest global Lipschitz constant is defined as
\[
    \Lip(N):=
    \sup_{\substack{x,y\in\R^n\\x\neq y}}
    \frac{\|N(x)-N(y)\|}{\|x-y\|}.
\]
\end{definition}

\begin{figure}[H]
    \centering
    \includegraphics[width=1.0\linewidth]{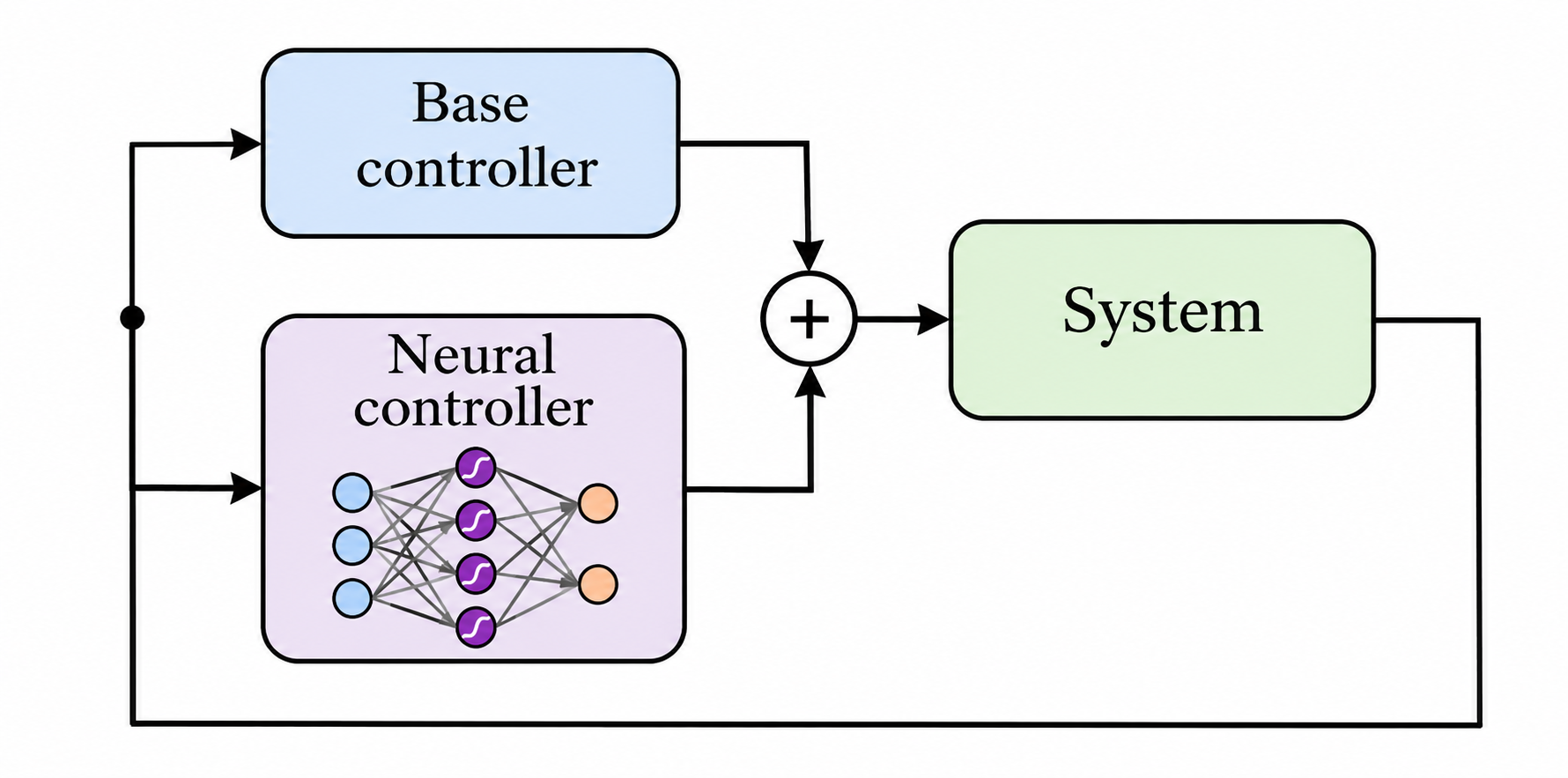}
    \caption{Neural controller architecture}
    \label{fig:placeholder}
\end{figure}

The control input is decomposed into a fixed nominal feedback and a
trainable neural correction as Fig.~\ref{fig:placeholder} and
\begin{equation}
    u=u_b(x)+N_\theta(x),
    \qquad N_\theta(0)=0,
    \label{eq:neural_controller}
\end{equation}
where \(u_b:\R^n\rightarrow\R^m\) is a locally Lipschitz continuous
feedback with \(u_b(0)=0\), and \(N_\theta:\R^n\rightarrow\R^m\)
is a globally Lipschitz continuous neural network with trainable
parameters \(\theta\in\R^p\). The nominal feedback is designed offline
solely to establish a Lyapunov-compatible drift, while the neural
correction is learned to improve closed-loop performance without
compromising the stability certificate. No optimality requirement is
imposed on \(u_b\).

Let \(V:\R^n\rightarrow\R_{\geq0}\) be a continuously differentiable,
positive definite, and radially unbounded function, with \(V(0)=0\)
and \(V(x)>0\) for all \(x\neq0\). Instead of requiring the uncontrolled
system to be asymptotically stable, we design \(u_b\) to satisfy
\begin{equation}
    \nabla V(x)^\top[f(x)+g(x)u_b(x)]<0,
    \quad \forall x\neq0.
    \label{eq:nominal_lyapunov}
\end{equation}
Equivalently, the nominal feedback must satisfy
\(\nabla V(x)^\top g(x)u_b(x)<-\nabla V(x)^\top f(x)\) for all
\(x\neq0\). This design condition removes the requirement of open-loop stability.
In particular, if
\(g(x)^\top\nabla V(x)=0\) at a nonzero state, feasibility requires
\(\nabla V(x)^\top f(x)<0\) at that state. The subsequent analysis
applies whenever a locally Lipschitz feedback satisfying
\eqref{eq:nominal_lyapunov} has been constructed; its existence is
not guaranteed for arbitrary nonlinear systems. If the uncontrolled
system already satisfies the desired Lyapunov inequality, one may
simply select \(u_b\equiv0\).

Define the shaped drift as \(f_b(x):=f(x)+g(x)u_b(x)\). Once the
nominal feedback has been designed, it is held fixed throughout
learning. The resulting closed-loop dynamics are
\begin{equation}
    \dot{x}=f_b(x)+g(x)N_\theta(x).
    \label{eq:closed_loop}
\end{equation}
Since \(f(0)=0\), \(u_b(0)=0\), and \(N_\theta(0)=0\), the origin
remains an equilibrium for every admissible neural correction.
Condition \eqref{eq:nominal_lyapunov} also implies global asymptotic
stability of the nominal closed loop. The role of learning is thus
performance optimization within a stability-certified feedback family,
rather than stabilization from scratch.

The objective is to optimize the closed-loop performance 
over a prescribed family of initial conditions while 
preserving global asymptotic stability. In particular, 
consider the finite-horizon performance index
\begin{equation}
    J(\theta)=
    \E_{x_0\sim\mathcal{D}}
    \left[
        \int_0^T
        \ell(x(t),u(t))\,dt
    \right],
    \label{eq:performance_index}
\end{equation}
where \(\mathcal{D}\) is a prescribed distribution of initial 
conditions, \(T>0\) is the optimization horizon, and 
\(\ell:\R^n\times\R^m\rightarrow\R_{\geq 0}\) is a 
continuous running cost evaluated using the total applied input
\(u(t)=u_b(x(t))+N_\theta(x(t))\). A particular choice is 
\(\ell(x,u)=x^\top Qx+u^\top Ru\), with \(Q\succ0\) and 
\(R\succ0\).

The stability-constrained learning problem is formulated as
\begin{equation}
\begin{aligned}
    \min_{\theta\in\R^p}\quad & J(\theta)\\
    \mathrm{s.t.}\quad
    & \dot{x}=f_b(x)+g(x)N_\theta(x),\\
    & N_\theta(0)=0,\\
    & \dot{V}(x,\theta)<0,\quad \forall x\neq0.
\end{aligned}
\label{eq:constrained_learning}
\end{equation}

Rather than explicitly enforcing the Lyapunov inequality 
during training, this paper seeks a direct parameterization 
of the neural correction such that closed-loop stability 
is guaranteed for every admissible realization of its 
trainable parameters. To this end, a system-dependent 
Lipschitz bound is first derived from the Lyapunov 
inequality and subsequently incorporated into the neural 
network architecture.

\subsection{Optimal Lipschitz Bound Computation}
\label{subsec:lipschitz_bound}

For the fixed nominal feedback satisfying \eqref{eq:nominal_lyapunov},
the time derivative of \(V\) along the trajectories of \eqref{eq:closed_loop} 
satisfies
\begin{equation}
\begin{aligned}
    \dot{V}(x,\theta)
    &=\nabla V(x)^\top
    \big[f_b(x)+g(x)N_\theta(x)\big]\\
    &=\nabla V(x)^\top f_b(x)
    +\nabla V(x)^\top g(x)N_\theta(x)\\
    &\leq\nabla V(x)^\top f_b(x)\\
    &\quad+
    \|g(x)^\top\nabla V(x)\|
    \|N_\theta(x)\|.
\end{aligned}
\label{eq:lyapunov_derivative}
\end{equation}

Since \(N_\theta(0)=0\), it follows from 
\eqref{eq:lipschitz_definition} that
\(\|N_\theta(x)\|
=\|N_\theta(x)-N_\theta(0)\|
\leq\Lip(N_\theta)\|x\|\).
Consequently, for any \(\Gamma\geq0\) satisfying 
\(\Lip(N_\theta)\leq\Gamma\), 
\eqref{eq:lyapunov_derivative} yields
\begin{equation}
\begin{aligned}
    \dot{V}(x,\theta)
    &\leq\nabla V(x)^\top f_b(x)\\
    &\quad+
    \Gamma\|g(x)^\top\nabla V(x)\|\|x\|.
\end{aligned}
\label{eq:lyapunov_lipschitz}
\end{equation}

Define the set
\(\Omega_g:=\{x\in\R^n\setminus\{0\}:
\|g(x)^\top\nabla V(x)\|>0\}\), and introduce the 
nonnegative functions
\[
\begin{aligned}
    a_V(x)&:=-\nabla V(x)^\top f_b(x),\\
    b_V(x)&:=\|g(x)^\top\nabla V(x)\|\|x\|.
\end{aligned}
\]
For \(x\in\Omega_g\), a sufficient condition for strict 
Lyapunov decrease is \(\Gamma<a_V(x)/b_V(x)\). For 
\(x\notin\Omega_g\) with \(x\neq0\), the control-dependent 
term vanishes and strict negativity follows directly from 
\eqref{eq:nominal_lyapunov}.

\begin{definition}[Lyapunov-induced Lipschitz margin]
\label{def:lipschitz_margin}
Given the nonlinear system \eqref{eq:nonlinear_system},
a fixed nominal feedback, and a Lyapunov function satisfying
\eqref{eq:nominal_lyapunov}, the Lyapunov-induced 
Lipschitz margin is defined as
\begin{equation}
    \Gamma^\star:=
    \inf_{x\in\Omega_g}
    \frac{-\nabla V(x)^\top f_b(x)}
    {\|g(x)^\top\nabla V(x)\|\|x\|}.
    \label{eq:optimal_lipschitz_margin}
\end{equation}
\end{definition}

\begin{assumption}
\label{ass:lipschitz_margin}
The set \(\Omega_g\) is nonempty, and the 
Lyapunov-induced Lipschitz margin satisfies
\(0<\Gamma^\star<\infty\).
\end{assumption}

By Definition~\ref{def:lipschitz_margin}, the computation 
of \(\Gamma^\star\) can equivalently be formulated as the 
following semi-infinite optimization problem:
\begin{equation}
\begin{aligned}
    \Gamma^\star=\sup_{\Gamma\geq0}\quad &\Gamma\\
    \mathrm{s.t.}\quad
    &a_V(x)-\Gamma b_V(x)\geq0,\\
    &\forall x\in\Omega_g.
\end{aligned}
\label{eq:semi_infinite_optimization}
\end{equation}
Unlike conventional approaches that prescribe a Lipschitz 
constant a priori, \eqref{eq:semi_infinite_optimization} 
determines the largest admissible Lipschitz margin 
associated with the shaped drift, the input mapping, and the prescribed 
Lyapunov function. To ensure strict Lyapunov decrease, 
introduce a design factor \(\rho\in(0,1)\) and define the 
admissible Lipschitz budget as
\begin{equation}
    \Gamma_d:=\rho\Gamma^\star.
    \label{eq:admissible_lipschitz_budget}
\end{equation}

\begin{theorem}[Lyapunov-induced stability certificate]
\label{thm:lyapunov_lipschitz_stability}
Suppose that the nominal feedback satisfies
\eqref{eq:nominal_lyapunov} and Assumption~\ref{ass:lipschitz_margin}
holds. Then, for any globally Lipschitz continuous neural correction satisfying 
\(N_\theta(0)=0\) and 
\(\Lip(N_\theta)\leq\Gamma_d\), where \(\Gamma_d\) is 
defined in \eqref{eq:admissible_lipschitz_budget}, the 
origin of the closed-loop system \eqref{eq:closed_loop} 
is globally asymptotically stable.
\end{theorem}

\begin{proof}
By \eqref{eq:optimal_lipschitz_margin}, 
\(\Gamma^\star b_V(x)\leq a_V(x)\) for all 
\(x\in\Omega_g\). Substituting 
\(\Lip(N_\theta)\leq\Gamma_d=\rho\Gamma^\star\) into 
\eqref{eq:lyapunov_lipschitz} gives
\begin{equation}
\begin{aligned}
    \dot{V}(x,\theta)
    &\leq-a_V(x)+\Gamma_d b_V(x)\\
    &=-a_V(x)+\rho\Gamma^\star b_V(x)\\
    &\leq-(1-\rho)a_V(x)\\
    &=(1-\rho)\nabla V(x)^\top f_b(x).
\end{aligned}
\label{eq:strict_lyapunov_decrease}
\end{equation}
Since \(\rho\in(0,1)\) and \(a_V(x)>0\) for all 
\(x\neq0\), one obtains \(\dot{V}(x,\theta)<0\) for all 
\(x\in\Omega_g\). For \(x\notin\Omega_g\) with 
\(x\neq0\), \(b_V(x)=0\), and hence 
\(\dot{V}(x,\theta)=-a_V(x)<0\). Therefore, 
\(\dot{V}(x,\theta)<0\) for every nonzero state. Since 
\(V\) is positive definite and radially unbounded, its 
sublevel sets are compact and positively invariant. 
Together with local Lipschitz continuity of the closed-loop 
vector field, this ensures forward completeness and global 
asymptotic stability of the origin.
\end{proof}

\begin{corollary}
\label{cor:exponential_stability}
Under the conditions of 
Theorem~\ref{thm:lyapunov_lipschitz_stability}, suppose 
additionally that there exist constants \(c_1,c_2,c_3>0\) 
such that
\[
\begin{aligned}
    c_1\|x\|^2&\leq V(x)\leq c_2\|x\|^2,\\
    \nabla V(x)^\top f_b(x)&\leq-c_3\|x\|^2,
\end{aligned}
\]
for all \(x\in\R^n\). Then the origin of 
\eqref{eq:closed_loop} is globally exponentially stable, 
with
\begin{equation}
    \|x(t)\|\leq
    \sqrt{\frac{c_2}{c_1}}\,
    e^{-\lambda t}\|x(0)\|,
    \label{eq:exponential_stability}
\end{equation}
where \(\lambda=(1-\rho)c_3/(2c_2)>0\).
\end{corollary}

\begin{proof}
From \eqref{eq:strict_lyapunov_decrease}, which also 
holds whenever \(b_V(x)=0\), one has
\[
\begin{aligned}
    \dot{V}(x,\theta)
    &\leq-(1-\rho)c_3\|x\|^2\\
    &\leq-\frac{(1-\rho)c_3}{c_2}V(x).
\end{aligned}
\]
Integration yields 
\(V(x(t))\leq V(x(0))e^{-2\lambda t}\). Combining this 
inequality with the quadratic bounds on \(V\) gives 
\eqref{eq:exponential_stability}.
\end{proof}

The following proposition establishes the tightness of 
\(\Gamma^\star\) with respect to the prescribed Lyapunov 
function, the fixed nominal feedback, and the class of globally Lipschitz
neural corrections.

\begin{proposition}[Tightness of the Lipschitz margin]
\label{prop:tightness}
Let
\[
    \mathcal{N}_\Gamma:=
    \left\{
        N:\R^n\rightarrow\R^m:
        N(0)=0,\ \Lip(N)\leq\Gamma
    \right\}.
\]
Under the nominal design condition \eqref{eq:nominal_lyapunov}
and Assumption~\ref{ass:lipschitz_margin}, for any 
\(\Gamma>\Gamma^\star\), there exist a feedback policy 
\(N\in\mathcal{N}_\Gamma\) and a nonzero state 
\(\bar{x}\in\Omega_g\) such that 
\(\nabla V(\bar{x})^\top
[f_b(\bar{x})+g(\bar{x})N(\bar{x})]>0\).
\end{proposition}

\begin{proof}
Since \(\Gamma>\Gamma^\star\), by the definition of the 
infimum there exists \(\bar{x}\in\Omega_g\) such that 
\(a_V(\bar{x})<\Gamma b_V(\bar{x})\). Let 
\(q=g(\bar{x})^\top\nabla V(\bar{x})\neq0\) and consider 
the linear feedback policy \(N(z)=Kz\), where
\[
    K=\Gamma
    \frac{q\bar{x}^\top}
    {\|q\|\|\bar{x}\|}.
\]
Since \(K\) is a rank-one matrix with 
\(\|K\|_2=\Gamma\), it follows that 
\(N\in\mathcal{N}_\Gamma\). Moreover,
\[
    q^\top N(\bar{x})
    =\Gamma\|q\|\|\bar{x}\|
    =\Gamma b_V(\bar{x}).
\]
Consequently,
\[
    \dot{V}(\bar{x},N)
    =-a_V(\bar{x})+\Gamma b_V(\bar{x})>0.
\]
This completes the proof.
\end{proof}

\begin{remark}
\label{rem:lipschitz_margin}
Proposition~\ref{prop:tightness} establishes that 
\(\Gamma^\star\) is the supremal Lipschitz bound for which 
strict decrease of the prescribed Lyapunov function can 
be guaranteed uniformly over the considered feedback 
class. This result does not imply that every controller 
with a Lipschitz constant exceeding \(\Gamma^\star\) 
destabilizes the system. At the boundary 
\(\Gamma=\Gamma^\star\), strict Lyapunov decrease depends 
on whether the infimum in 
\eqref{eq:optimal_lipschitz_margin} is attained. The design 
factor \(\rho\in(0,1)\) avoids this boundary case.
\end{remark}

\begin{remark}
\label{rem:numerical_computation}
The optimization problem 
\eqref{eq:semi_infinite_optimization} is solved offline, 
after fixing \(u_b\) and \(V\), independently of the neural network
architecture and its trainable parameters. If the exact value of 
\(\Gamma^\star\) cannot be obtained analytically, any 
certified positive lower bound 
\(0<\underline{\Gamma}\leq\Gamma^\star\) can be used by 
setting \(\Gamma_d=\rho\underline{\Gamma}\). An estimate 
obtained solely through local optimization or finite 
sampling does not, in general, provide such a certificate.
\end{remark}

The resulting Lipschitz budget \(\Gamma_d\) is fixed 
throughout the subsequent learning process. The next 
section develops a direct parameterization of neural 
controllers that guarantees 
\(\Lip(N_\theta)\leq\Gamma_d\) for arbitrary values of 
the free trainable parameters, thereby eliminating the 
explicit stability constraint in 
\eqref{eq:constrained_learning}.

In the subsequent parameterization, the equilibrium-preserving neural
correction may be written as \(\pi_\theta(x)=N_\theta(x)-N_\theta(0)\),
where \(N_\theta\) denotes the underlying network. The applied input is
then \(u=u_b(x)+\pi_\theta(x)\), and the Lipschitz budget applies to
\(\pi_\theta\), not to the total feedback.

% ============================================================
% 3. DIRECT PARAMETERIZATION AND STABILITY-GUARANTEED LEARNING
% ============================================================

% ============================================================
% 3. DIRECT PARAMETERIZATION AND STABILITY-GUARANTEED LEARNING
% ============================================================

\section{Direct Parameterization and 
Stability-Guaranteed Learning}
\label{sec:main_results}

Based on the Lipschitz budget \(\Gamma_d=\rho\Gamma^\star\) 
obtained in Section~\ref{sec:problem_formulation}, this 
section develops a direct parameterization of neural 
controllers that preserves the prescribed Lipschitz bound 
for arbitrary values of the trainable parameters, thereby 
enabling unconstrained learning with guaranteed closed-loop 
stability.

\subsection{Learnable Lipschitz Allocation}
\label{subsec:lipschitz_allocation}

Consider an \(L\)-layer feedforward neural network 
\(N_\theta:\R^n\rightarrow\R^m\), described by
\begin{equation}
\begin{aligned}
    h_0&=x,\\
    h_i&=\sigma_i(W_ih_{i-1}+b_i),
    \quad i=1,\ldots,L,\\
    N_\theta(x)&=h_L,
\end{aligned}
\label{eq:neural_network_architecture}
\end{equation}
where \(W_i\in\R^{n_i\times n_{i-1}}\), 
\(b_i\in\R^{n_i}\), \(n_0=n\), and \(n_L=m\). 
The activation mappings 
\(\sigma_i:\R^{n_i}\rightarrow\R^{n_i}\) are assumed 
to satisfy \(\Lip(\sigma_i)\leq1\), including the 
identity mapping for the output layer.

For any \(x,y\in\R^n\), let \(h_i(x)\) and \(h_i(y)\) 
denote the corresponding intermediate representations. 
It follows that
\[
\begin{aligned}
    \|h_i(x)-h_i(y)\|
    &\leq\|W_i(h_{i-1}(x)-h_{i-1}(y))\|\\
    &\leq\|W_i\|_2
    \|h_{i-1}(x)-h_{i-1}(y)\|.
\end{aligned}
\]
% Applying the above inequality recursively yields
% \begin{equation}
%     \Lip(N_\theta)\leq
%     \prod_{i=1}^{L}\|W_i\|_2.
%     \label{eq:network_lipschitz_product}
% \end{equation}
% Therefore, a sufficient condition for satisfying the 
% prescribed Lipschitz budget is
% \begin{equation}
%     \prod_{i=1}^{L}\|W_i\|_2\leq\Gamma_d.
%     \label{eq:product_spectral_constraint}
% \end{equation}

% \begin{figure}[H]
%     \centering
%     \includegraphics[width=\linewidth]{Anh/A2.png}
%     \caption{Caption}
%     \label{fig:placeholder}
% \end{figure}

Applying the above inequality recursively yields
\begin{equation}
    \Lip(N_\theta)\leq
    \prod_{i=1}^{L}\|W_i\|_2.
    \label{eq:network_lipschitz_product}
\end{equation}
Therefore, a sufficient condition for satisfying the
prescribed Lipschitz budget is
\begin{equation}
    \prod_{i=1}^{L}\|W_i\|_2\leq\Gamma_d.
    \label{eq:product_spectral_constraint}
\end{equation}

\begin{figure}[H]
    \centering
    \includegraphics[width=\linewidth]{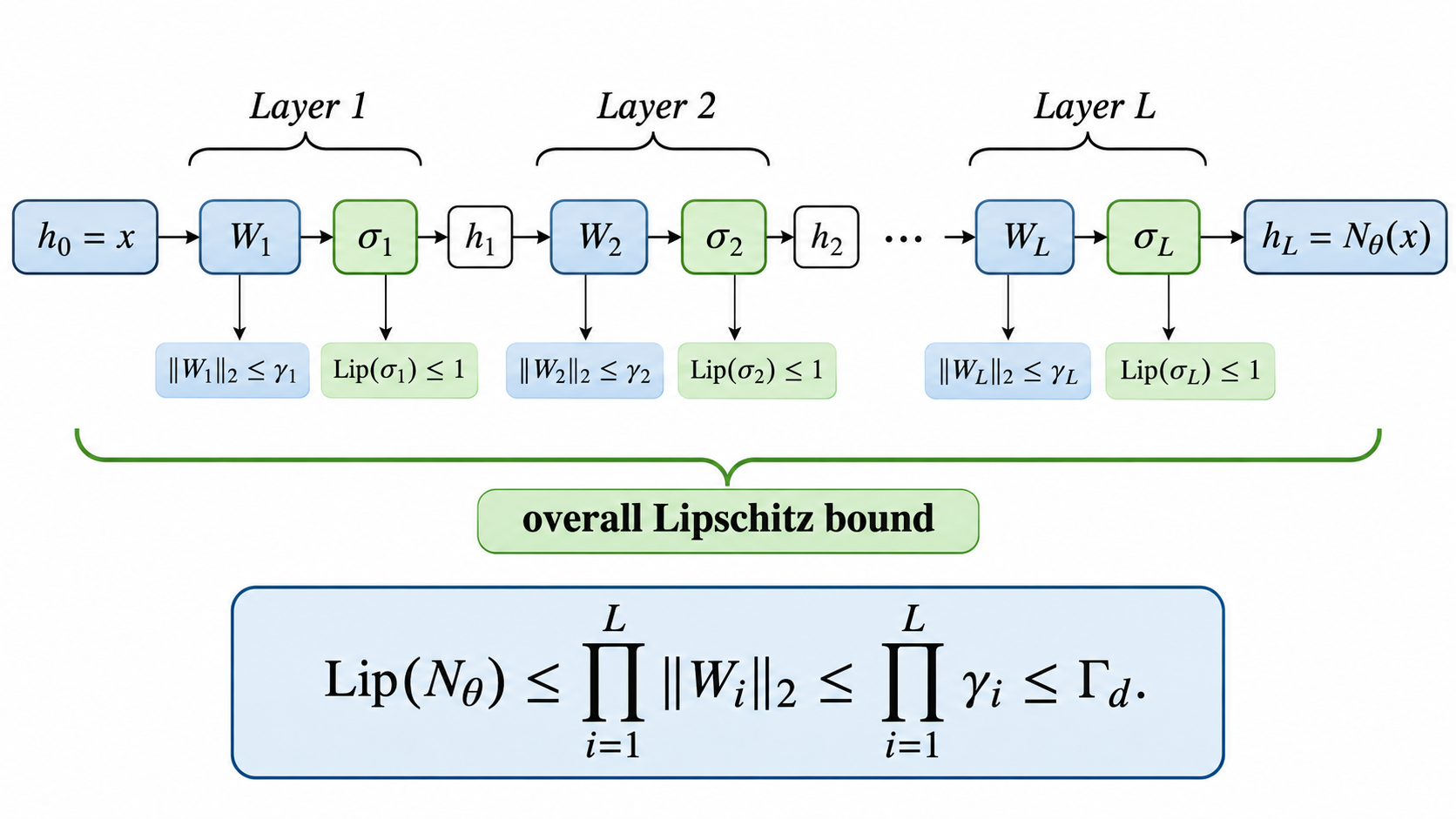}
    \caption{Layer-wise Lipschitz allocation and global
    Lipschitz certification of a feedforward neural network.}
    \label{fig:lipschitz_allocation}
\end{figure}

This condition can be enforced by assigning an individual
Lipschitz bound \(\gamma_i\) to each layer, such that
\(\|W_i\|_2\leq\gamma_i\) and
\(\prod_{i=1}^{L}\gamma_i\leq\Gamma_d\).
As illustrated in Fig.~\ref{fig:lipschitz_allocation},
the overall Lipschitz bound is determined by the
multiplicative composition of the individual layer-wise
bounds. This observation motivates the development of
a systematic allocation strategy for distributing the
prescribed Lipschitz budget among the network layers.

A uniform layer-wise allocation imposes 
\(\|W_i\|_2\leq\Gamma_d^{1/L}\) for every 
\(i=1,\ldots,L\). However, 
\eqref{eq:product_spectral_constraint} only constrains 
the product of the spectral norms rather than their 
individual magnitudes. Define the corresponding feasible 
weight sets as
\[
\begin{aligned}
    \mathcal{W}_{\mathrm{fix}}
    &:=
    \left\{(W_i)_{i=1}^{L}:
    \|W_i\|_2\leq\Gamma_d^{1/L},\ \forall i
    \right\},\\
    \mathcal{W}_{\Gamma_d}
    &:=
    \left\{(W_i)_{i=1}^{L}:
    \prod_{i=1}^{L}\|W_i\|_2\leq\Gamma_d
    \right\}.
\end{aligned}
\]
For \(L\geq2\) and \(\Gamma_d>0\), one has
\begin{equation}
    \mathcal{W}_{\mathrm{fix}}
    \subsetneq
    \mathcal{W}_{\Gamma_d}.
    \label{eq:strict_weight_inclusion}
\end{equation}
Indeed, the inclusion follows directly from 
\(\prod_{i=1}^{L}\Gamma_d^{1/L}=\Gamma_d\).
To establish strictness, consider weight matrices with 
spectral norms \(r_1=c\Gamma_d^{1/L}\), 
\(r_2=c^{-1}\Gamma_d^{1/L}\), and 
\(r_i=\Gamma_d^{1/L}\) for \(i=3,\ldots,L\), where 
\(c>1\). Then \(\prod_{i=1}^{L}r_i=\Gamma_d\), while 
\(r_1>\Gamma_d^{1/L}\).

To avoid prescribing fixed layer-wise bounds, introduce 
positive allocation variables \(\gamma_i>0\) satisfying
\begin{equation}
    \|W_i\|_2\leq\gamma_i,\qquad
    \prod_{i=1}^{L}\gamma_i\leq\Gamma_d.
    \label{eq:layerwise_allocation_constraint}
\end{equation}
Using the logarithmic transformation 
\(s_i=\log\gamma_i\), the multiplicative constraint 
in \eqref{eq:layerwise_allocation_constraint} becomes
\[
    \prod_{i=1}^{L}\gamma_i\leq\Gamma_d
    \quad\Longleftrightarrow\quad
    \sum_{i=1}^{L}s_i\leq\log\Gamma_d.
\]
Let \(\alpha=[\alpha_1,\ldots,\alpha_L]^\top\in\R^L\) 
be a vector of unconstrained trainable parameters and 
define \(\bar{\alpha}:=L^{-1}\sum_{j=1}^{L}\alpha_j\). 
The proposed logarithmic allocation is given by
\[
    s_i(\alpha)=
    \frac{\log\Gamma_d}{L}
    +\alpha_i-\bar{\alpha},
\]
which yields the direct parameterization
\begin{equation}
    \gamma_i(\alpha)=
    \Gamma_d^{1/L}
    \exp\left(
        \alpha_i-\frac{1}{L}
        \sum_{j=1}^{L}\alpha_j
    \right).
    \label{eq:proposed_lipschitz_allocation}
\end{equation}

Equivalently, define the orthogonal projection matrix 
\(P_L:=I_L-L^{-1}\mathbf{1}_L\mathbf{1}_L^\top\), 
where \(\mathbf{1}_L\in\R^L\) is the all-ones vector. 
Then \(P_L^\top=P_L\), \(P_L^2=P_L\), 
\(P_L\mathbf{1}_L=0\), and 
\(\operatorname{rank}(P_L)=L-1\). The vector form of 
\eqref{eq:proposed_lipschitz_allocation} is
\[
\begin{aligned}
    s(\alpha)
    &=\frac{\log\Gamma_d}{L}\mathbf{1}_L+P_L\alpha,\\
    \gamma(\alpha)&=\exp(s(\alpha)),
\end{aligned}
\]
where the exponential is applied element-wise.

\begin{lemma}[Exact Lipschitz budget allocation]
\label{lem:exact_budget_allocation}
For any \(\Gamma_d>0\), the mapping 
\eqref{eq:proposed_lipschitz_allocation} satisfies
\begin{equation}
    \gamma_i(\alpha)>0,\qquad
    \prod_{i=1}^{L}\gamma_i(\alpha)=\Gamma_d,
    \quad\forall\alpha\in\R^L.
    \label{eq:exact_budget_preservation}
\end{equation}
Moreover, it is surjective onto the allocation set
\[
    \mathcal{G}_{\Gamma_d}:=
    \left\{
        \gamma\in\R_{>0}^{L}:
        \prod_{i=1}^{L}\gamma_i=\Gamma_d
    \right\}.
\]
\end{lemma}

\begin{proof}
Positivity follows from \(\Gamma_d>0\) and the 
exponential mapping. Furthermore,
\[
\begin{aligned}
    \prod_{i=1}^{L}\gamma_i(\alpha)
    &=\Gamma_d
    \exp\left(
        \sum_{i=1}^{L}\alpha_i-L\bar{\alpha}
    \right)\\
    &=\Gamma_d.
\end{aligned}
\]
To establish surjectivity, consider any 
\(\gamma^\star\in\mathcal{G}_{\Gamma_d}\) and choose 
\(\alpha_i^\star=\log\gamma_i^\star\). Since
\[
    \bar{\alpha}^\star
    =\frac{1}{L}\sum_{j=1}^{L}\log\gamma_j^\star
    =\frac{\log\Gamma_d}{L},
\]
substitution into 
\eqref{eq:proposed_lipschitz_allocation} yields
\[
\begin{aligned}
    \gamma_i(\alpha^\star)
    &=\Gamma_d^{1/L}
    \exp\left(
        \log\gamma_i^\star
        -\frac{\log\Gamma_d}{L}
    \right)\\
    &=\gamma_i^\star,
    \qquad i=1,\ldots,L.
\end{aligned}
\]
Hence, the mapping is surjective onto 
\(\mathcal{G}_{\Gamma_d}\).
\end{proof}

\begin{remark}
\label{rem:allocation_redundancy}
The allocation is invariant under translations along 
\(\mathbf{1}_L\), i.e., 
\(\gamma(\alpha+c\mathbf{1}_L)=\gamma(\alpha)\) for 
any \(c\in\R\). Thus, only \(L-1\) independent degrees 
of freedom are required. A nonredundant representation 
can alternatively be obtained by selecting 
\(B_L\in\R^{L\times(L-1)}\) satisfying 
\(B_L^\top B_L=I_{L-1}\) and 
\(B_L^\top\mathbf{1}_L=0\), and defining
\[
    \gamma_i(\beta)=
    \Gamma_d^{1/L}\exp([B_L\beta]_i),
    \qquad \beta\in\R^{L-1}.
\]
For simplicity, the representation 
\eqref{eq:proposed_lipschitz_allocation} is adopted 
throughout this paper.
\end{remark}

\subsection{Direct Parameterization of Neural Controllers}
\label{subsec:direct_parameterization}

Inspired by the recent comprehensive review
\citep{manchester2026review} and the direct parameterization
frameworks developed in
\citep{wang2023direct,revay2024ren}, we present the following
direct parameterization approach. Given the learnable allocation 
\eqref{eq:proposed_lipschitz_allocation}, introduce 
unconstrained matrices 
\(A_i\in\R^{n_i\times n_{i-1}}\) and define the 
normalized matrices
\[
    \widehat{A}_i:=
    \frac{A_i}{\max\{1,\|A_i\|_2\}},
    \qquad i=1,\ldots,L.
\]
The weight matrices are directly parameterized as
\begin{equation}
\begin{aligned}
    W_i(A_i,\alpha)
    &=\gamma_i(\alpha)\widehat{A}_i\\
    &=
    \frac{
        \Gamma_d^{1/L}
        e^{\alpha_i-\bar{\alpha}}A_i
    }{
        \max\{1,\|A_i\|_2\}
    }.
\end{aligned}
\label{eq:direct_weight_parameterization}
\end{equation}
Consequently, each weight matrix satisfies
\[
\begin{aligned}
    \|W_i(A_i,\alpha)\|_2
    &=\gamma_i(\alpha)
    \frac{\|A_i\|_2}{\max\{1,\|A_i\|_2\}}\\
    &\leq\gamma_i(\alpha).
\end{aligned}
\]
Let 
\(\mathcal{A}:=\prod_{i=1}^{L}
\R^{n_i\times n_{i-1}}\) and define the mapping
\[
\begin{aligned}
    \Phi:\mathcal{A}\times\R^L
    &\longrightarrow
    \prod_{i=1}^{L}\R^{n_i\times n_{i-1}},\\
    \Phi(A,\alpha)
    &:=(W_i(A_i,\alpha))_{i=1}^{L}.
\end{aligned}
\]

\begin{theorem}[Completeness and Lipschitz guarantee]
\label{thm:direct_parameterization}
Consider the neural network 
\eqref{eq:neural_network_architecture} with 
\(\Lip(\sigma_i)\leq1\) for all \(i=1,\ldots,L\). 
For any \(\Gamma_d>0\), the direct parameterization 
\eqref{eq:direct_weight_parameterization} satisfies 
the following properties:

\begin{enumerate}[label=(\roman*),leftmargin=*]
    \item For arbitrary free parameters 
    \(A\in\mathcal{A}\) and \(\alpha\in\R^L\),
    \begin{equation}
        \prod_{i=1}^{L}\|W_i(A_i,\alpha)\|_2
        \leq\Gamma_d.
        \label{eq:certified_spectral_product}
    \end{equation}

    \item The resulting neural network satisfies
    \begin{equation}
        \Lip(N_\theta)\leq\Gamma_d
        \label{eq:certified_network_lipschitz}
    \end{equation}
    for arbitrary values of the free weight and bias 
    parameters.

    \item The mapping \(\Phi\) is surjective onto 
    \(\mathcal{W}_{\Gamma_d}\), i.e.,
    \begin{equation}
        \operatorname{Im}(\Phi)
        =\mathcal{W}_{\Gamma_d}.
        \label{eq:parameterization_surjectivity}
    \end{equation}
\end{enumerate}
\end{theorem}

\begin{proof}
(i) From \eqref{eq:direct_weight_parameterization} 
and Lemma~\ref{lem:exact_budget_allocation}, one obtains
\[
\begin{aligned}
    \prod_{i=1}^{L}\|W_i(A_i,\alpha)\|_2
    &=
    \prod_{i=1}^{L}
    \gamma_i(\alpha)
    \frac{\|A_i\|_2}{\max\{1,\|A_i\|_2\}}\\
    &\leq\prod_{i=1}^{L}\gamma_i(\alpha)\\
    &=\Gamma_d.
\end{aligned}
\]

(ii) Combining 
\eqref{eq:network_lipschitz_product} with 
\eqref{eq:certified_spectral_product} gives
\[
\begin{aligned}
    \|N_\theta(x)-N_\theta(y)\|
    &\leq
    \left(
        \prod_{i=1}^{L}\|W_i\|_2
    \right)\|x-y\|\\
    &\leq\Gamma_d\|x-y\|,
    \qquad\forall x,y\in\R^n.
\end{aligned}
\]
Hence, \(\Lip(N_\theta)\leq\Gamma_d\).

(iii) Property (i) establishes 
\(\operatorname{Im}(\Phi)\subseteq
\mathcal{W}_{\Gamma_d}\). To prove the reverse 
inclusion, consider any 
\(W^\star=(W_i^\star)_{i=1}^{L}
\in\mathcal{W}_{\Gamma_d}\) and let 
\(r_i:=\|W_i^\star\|_2\). Then 
\(\prod_{i=1}^{L}r_i\leq\Gamma_d\).

First, suppose that \(r_i>0\) for all \(i\). Define
\[
    \kappa:=
    \left(
        \frac{\Gamma_d}{\prod_{i=1}^{L}r_i}
    \right)^{1/L}\geq1,
    \qquad
    \gamma_i^\star:=\kappa r_i.
\]
It follows that
\[
    \gamma_i^\star\geq r_i,\qquad
    \prod_{i=1}^{L}\gamma_i^\star
    =\kappa^L\prod_{i=1}^{L}r_i
    =\Gamma_d.
\]
By Lemma~\ref{lem:exact_budget_allocation}, there 
exists \(\alpha^\star\in\R^L\) satisfying 
\(\gamma_i(\alpha^\star)=\gamma_i^\star\). In 
particular, one may choose 
\(\alpha_i^\star=\log\gamma_i^\star\). Let
\[
    A_i^\star:=\frac{W_i^\star}{\gamma_i^\star}.
\]
Since 
\(\|A_i^\star\|_2=r_i/\gamma_i^\star\leq1\), 
one obtains
\[
\begin{aligned}
    W_i(A_i^\star,\alpha^\star)
    &=\gamma_i^\star
    \frac{A_i^\star}
    {\max\{1,\|A_i^\star\|_2\}}\\
    &=\gamma_i^\star A_i^\star\\
    &=W_i^\star.
\end{aligned}
\]

If \(r_i=0\) for at least one \(i\), define 
\(\widetilde{r}_i:=\max\{r_i,\delta\}\) for 
\(\delta>0\). Since 
\(\lim_{\delta\rightarrow0^+}
\prod_{i=1}^{L}\widetilde{r}_i=0\), 
there exists a sufficiently small \(\delta>0\) 
such that
\[
    \prod_{i=1}^{L}\widetilde{r}_i
    \leq\Gamma_d.
\]
Choosing
\[
    \gamma_i^\star=
    \left(
        \frac{\Gamma_d}
        {\prod_{j=1}^{L}\widetilde{r}_j}
    \right)^{1/L}
    \widetilde{r}_i
\]
ensures \(\gamma_i^\star\geq r_i\) and 
\(\prod_{i=1}^{L}\gamma_i^\star=\Gamma_d\). 
The preceding construction again yields 
\(W_i(A_i^\star,\alpha^\star)=W_i^\star\) for 
all \(i\). Therefore, 
\(\mathcal{W}_{\Gamma_d}\subseteq
\operatorname{Im}(\Phi)\), which completes the 
proof.
\end{proof}

\begin{remark}
\label{rem:parameterization_completeness}
Theorem~\ref{thm:direct_parameterization} establishes 
completeness with respect to the product-constrained 
weight space \(\mathcal{W}_{\Gamma_d}\), rather than 
the entire class of \(\Gamma_d\)-Lipschitz neural 
networks. In particular,
\[
    \mathcal{W}_{\mathrm{fix}}
    \subsetneq
    \operatorname{Im}(\Phi)
    =\mathcal{W}_{\Gamma_d}
    \subseteq\mathcal{W}_{\mathrm{Lip}},
\]
where
\(\mathcal{W}_{\mathrm{Lip}}
:=\{W:\Lip(N_{W,b})\leq\Gamma_d\}\) for a fixed 
architecture and biases \(b\). Strict enlargement 
of the weight space does not necessarily imply strict 
enlargement of the represented function class.
\end{remark}

To preserve the equilibrium condition independently of 
the trainable biases, the neural feedback policy is 
constructed as
\begin{equation}
    \pi_\theta(x):=N_\theta(x)-N_\theta(0),
    \qquad u=\pi_\theta(x).
    \label{eq:equilibrium_preserving_controller}
\end{equation}
Clearly, \(\pi_\theta(0)=0\) for all \(\theta\), and
\[
\begin{aligned}
    \|\pi_\theta(x)-\pi_\theta(y)\|
    &=\|N_\theta(x)-N_\theta(y)\|\\
    &\leq\Gamma_d\|x-y\|.
\end{aligned}
\]
Therefore,
\begin{equation}
    \pi_\theta(0)=0,\qquad
    \Lip(\pi_\theta)=\Lip(N_\theta)\leq\Gamma_d.
    \label{eq:equilibrium_lipschitz_guarantee}
\end{equation}
The parameterization thus guarantees both equilibrium 
preservation and global Lipschitz continuity without 
imposing explicit constraints on the trainable 
parameters.

\begin{remark}
Among the mathematical techniques discussed above, direct
parameterization emerges as a particularly promising
approach for training neural networks under prescribed
Lipschitz constraints
\citep{revay2024ren,wang2023direct,wang2024monotone,
barbara2025r2dn,pauli2026lipkernel}.
Compared with the ADMM-based Lipschitz-constrained training
approaches developed in
\citep{pauli2022training,pauli2022semidefinite},
direct parameterization offers a structural computational
advantage by embedding the prescribed constraints directly
into the network architecture, thereby avoiding repeated
solutions of constrained optimization subproblems during
training. Consequently, standard unconstrained optimization
algorithms can be employed while the prescribed mathematical
properties are guaranteed by construction.
Following the comprehensive review in
\citep{manchester2026review}, several representative
unconstrained parameterizations of \(1\)-Lipschitz neural
layers include Spectral Normalization (SN),
Almost-Orthogonal Layers (AOL),
Cayley Transform (Cayley),
Skew Orthogonal Convolution (SOC),
Layer-wise Orthogonal Training (LOT),
SDP-based Lipschitz Layers (SLL), and
Sandwich Layers.
\end{remark}

\begin{remark}
The proposed approach addresses a different aspect of
neural network learning compared with existing methods.
Generally, two representative directions can be identified
in the literature. The first exploits quadratic constraints
(QCs) and integral quadratic constraints (IQCs) to
characterize the entire neural network through an aggregated
matrix representation, leading to matrix inequality-based
conditions for stability and robustness certification.
Incorporating such conditions directly into the learning
process typically requires solving constrained optimization
problems, which may introduce considerable computational
complexity
\citep{fazlyab2019efficient,yin2022stability,
yin2021imitation,gu2022recurrent,pauli2022training,
pauli2022semidefinite,junnarkar2022ren}.
The second direction focuses on imposing sensitivity or
contraction properties on neural networks to establish
network-wide certificates, either through architectural
parameterizations or regularization mechanisms during
training
\citep{miyato2018spectral,gouk2021regularisation,
revay2020contracting,revay2024ren,wang2023direct,
wang2024monotone,barbara2025r2dn}.
In contrast, the distinguishing feature of the present
work lies in its learning strategy for automatically
allocating the prescribed Lipschitz budget among individual
network layers. Rather than fixing the layer-wise bounds
a priori, the proposed framework treats their allocation
as part of the learning process, allowing the individual
bounds to adapt according to the control objective while
exactly preserving the global multiplicative Lipschitz
budget and, consequently, the prescribed closed-loop
stability certificate.
\end{remark}

\subsection{Stability-Guaranteed Unconstrained Learning}
\label{subsec:unconstrained_learning}

Let the complete vector of free trainable parameters be
\(\theta :=
\operatorname{col}(
\operatorname{vec}(A_1),\ldots,
\operatorname{vec}(A_L),
b_1,\ldots,b_L,\alpha)\in\R^p\),
where \(p=\sum_{i=1}^{L}(n_i n_{i-1}+n_i)+L\).
Under the feedback policy
\eqref{eq:equilibrium_preserving_controller},
the applied control input is
\(u=u_b(x)+\pi_\theta(x)\), and the closed-loop
dynamics are given by
\begin{equation}
    \dot{x}=F_\theta(x):=
    f_b(x)+g(x)\pi_\theta(x),
    \label{eq:parameterized_closed_loop}
\end{equation}
where \(f_b(x):=f(x)+g(x)u_b(x)\).

% ------------------------------------------------------------
% STABILITY GUARANTEE
% ------------------------------------------------------------

\begin{theorem}[Stability-guaranteed neural control]
\label{thm:guaranteed_neural_control}
Suppose that the nominal design condition
\eqref{eq:nominal_lyapunov} and
Assumption~\ref{ass:lipschitz_margin} hold.
Let \(\Gamma_d=\rho\Gamma^\star\), with
\(\rho\in(0,1)\), and consider the neural correction
\eqref{eq:equilibrium_preserving_controller}
with weight matrices given by
\eqref{eq:direct_weight_parameterization}.
Then, for every \(\theta\in\R^p\), the origin of
\eqref{eq:parameterized_closed_loop} is globally
asymptotically stable. Furthermore, the prescribed
Lyapunov function satisfies the common decrease condition
\begin{equation}
    \dot{V}(x,\theta)
    \leq (1-\rho)\nabla V(x)^\top f_b(x)<0,
    \quad \forall x\neq0,
    \label{eq:common_lyapunov_certificate}
\end{equation}
independently of the trainable parameters.
\end{theorem}

\begin{proof}
By Theorem~\ref{thm:direct_parameterization} and
\eqref{eq:equilibrium_lipschitz_guarantee},
one has \(\pi_\theta(0)=0\) and
\(\Lip(\pi_\theta)\leq\rho\Gamma^\star\)
for every \(\theta\in\R^p\).
Consequently,
\[
\begin{aligned}
    \dot{V}(x,\theta)
    &=\nabla V(x)^\top
    [f_b(x)+g(x)\pi_\theta(x)]\\
    &\leq -a_V(x)+\rho\Gamma^\star b_V(x)\\
    &\leq -(1-\rho)a_V(x)\\
    &=(1-\rho)\nabla V(x)^\top f_b(x).
\end{aligned}
\]
Since \(a_V(x)>0\) for all \(x\neq0\),
the conclusion follows from
Theorem~\ref{thm:lyapunov_lipschitz_stability}.
\end{proof}

% ------------------------------------------------------------
% STABILITY THROUGHOUT LEARNING
% ------------------------------------------------------------

\begin{corollary}[Stability throughout learning]
\label{cor:stability_during_learning}
Let \(\{\theta^{(k)}\}_{k\geq0}\subset\R^p\)
be any parameter sequence generated by a learning
algorithm. Under the conditions of
Theorem~\ref{thm:guaranteed_neural_control},
every intermediate neural correction satisfies
\[
\begin{aligned}
    \pi_{\theta^{(k)}}(0)&=0,\\
    \Lip(\pi_{\theta^{(k)}})&\leq\Gamma_d,\\
    \dot{V}(x,\theta^{(k)})
    &\leq-(1-\rho)a_V(x),
    \quad \forall x\neq0,
\end{aligned}
\]
for all \(k\geq0\). Hence, every intermediate
feedback policy
\(u=u_b(x)+\pi_{\theta^{(k)}}(x)\)
preserves closed-loop stability independently
of the convergence of the learning algorithm.
\end{corollary}

\begin{proof}
The result follows immediately from
Theorem~\ref{thm:guaranteed_neural_control},
since the common Lyapunov certificate holds
for arbitrary \(\theta\in\R^p\).
\end{proof}

\begin{figure}[H]
    \centering
    \includegraphics[width=\linewidth]{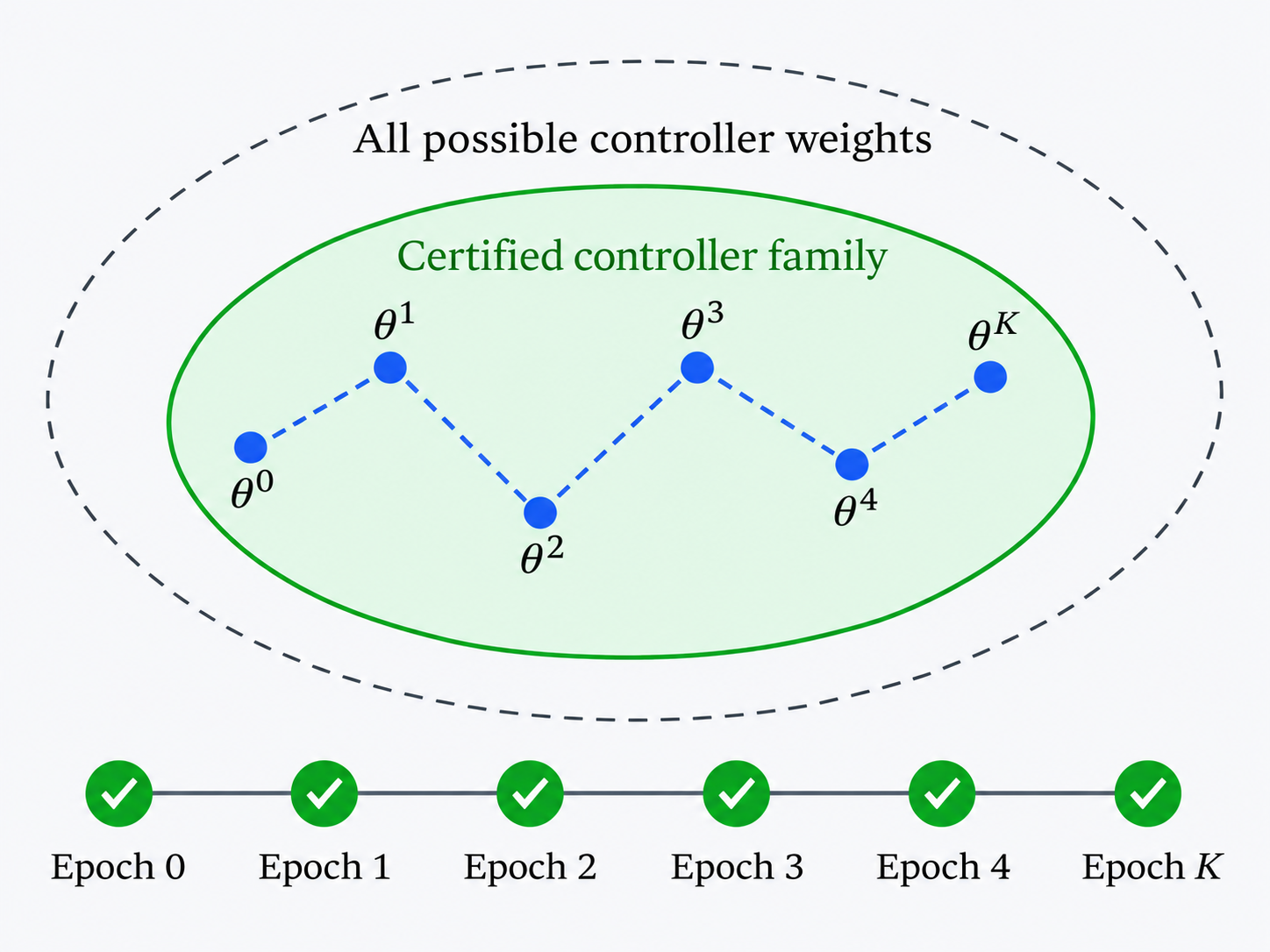}
    \caption{Conceptual illustration of stability-preserving
    learning through direct parameterization.}
    \label{fig:stability_preserving_learning}
\end{figure}

The practical implication of Corollary~\ref{cor:stability_during_learning} is illustrated
in Fig.~\ref{fig:stability_preserving_learning}.
Regardless of the evolution of the free trainable
parameters during optimization, the resulting controller
weights always remain within the certified controller
family. Consequently, closed-loop stability is preserved
at every training iteration without requiring additional
stability constraints or optimization-based projections.

% ------------------------------------------------------------
% EXPONENTIAL STABILITY
% ------------------------------------------------------------

\begin{corollary}[Exponential stability]
\label{cor:parameterized_exponential_stability}
Under the additional conditions of
Corollary~\ref{cor:exponential_stability},
the parameterized closed-loop system satisfies
\[
    \|x(t)\|
    \leq
    \sqrt{\frac{c_2}{c_1}}
    \exp\left(
        -\frac{(1-\rho)c_3}{2c_2}t
    \right)\|x(0)\|,
\]
uniformly over all \(\theta\in\R^p\).
\end{corollary}

\begin{proof}
The result follows from
\eqref{eq:common_lyapunov_certificate}
and the quadratic bounds on \(V\), as established
in Corollary~\ref{cor:exponential_stability}.
\end{proof}

% ------------------------------------------------------------
% UNCONSTRAINED PERFORMANCE OPTIMIZATION
% ------------------------------------------------------------

Since closed-loop stability is guaranteed by construction,
the constrained learning problem
\eqref{eq:constrained_learning}
can be replaced, over the certified controller family,
by the unconstrained parameter optimization problem
\begin{equation}
    \min_{\theta\in\R^p}J(\theta),
    \qquad
    J(\theta)=
    \E_{x_0\sim\mathcal{D}}
    \left[
        \int_0^T \ell(x(t),u(t))\,dt
    \right],
    \label{eq:unconstrained_neural_learning}
\end{equation}
where \(u(t)=u_b(x(t))+\pi_\theta(x(t))\)
and the state trajectory is generated by
\eqref{eq:parameterized_closed_loop}.
This formulation optimizes over the certified
controller family rather than the entire feasible set
of \eqref{eq:constrained_learning}.

Given a finite collection of initial conditions
\(\{x_{0,j}\}_{j=1}^{M}\), the empirical control
objective is defined as
\begin{equation}
    J_M(\theta)=
    \frac{1}{M}\sum_{j=1}^{M}
    \int_0^T
    \left(
        x_j^\top Qx_j+u_j^\top Ru_j
    \right)dt,
    \label{eq:empirical_control_objective}
\end{equation}
where \(x_j(0)=x_{0,j}\),
\(u_j=u_b(x_j)+\pi_\theta(x_j)\),
\(Q\succ0\), and \(R\succ0\).
The parameter gradients can be evaluated by
differentiating through the closed-loop dynamics
or, in numerical implementations, by automatic
differentiation through a discretized closed-loop rollout.

% ------------------------------------------------------------
% LEARNABLE LIPSCHITZ ALLOCATION
% ------------------------------------------------------------

In particular, differentiating the allocation mapping
\eqref{eq:proposed_lipschitz_allocation} yields
\(\partial\gamma_i/\partial\alpha_j
=\gamma_i(\delta_{ij}-1/L)\),
where \(\delta_{ij}\) denotes the Kronecker delta.
Since \(W_i=\gamma_i\widehat{A}_i\) and
\(\widehat{A}_i\) is independent of \(\alpha\),
one obtains
\(\partial W_i/\partial\alpha_j
=W_i(\delta_{ij}-1/L)\).

Define \(q=[q_1,\ldots,q_L]^\top\), where
\(q_i:=\langle\nabla_{W_i}J_M,W_i\rangle_F\)
and \(\langle X,Y\rangle_F
:=\operatorname{tr}(X^\top Y)\).
At differentiability points, the allocation gradient
is given by
\begin{equation}
    \nabla_\alpha J_M
    =P_Lq
    =q-\frac{\mathbf{1}_L^\top q}{L}\mathbf{1}_L,
    \label{eq:projected_allocation_gradient}
\end{equation}
where \(P_L=I_L-\mathbf{1}_L\mathbf{1}_L^\top/L\).
Since \(\mathbf{1}_L^\top P_L=0\), the allocation
gradient lies in the zero-sum subspace associated
with the logarithmic Lipschitz constraint.

% ------------------------------------------------------------
% PARAMETER UPDATE
% ------------------------------------------------------------

A gradient-based learning algorithm may update
the free parameters according to
\begin{equation}
\begin{aligned}
    A_i^{(k+1)}
    &=A_i^{(k)}
    -\eta_A^{(k)}
    \nabla_{A_i}J_M(\theta^{(k)}),\\
    b_i^{(k+1)}
    &=b_i^{(k)}
    -\eta_b^{(k)}
    \nabla_{b_i}J_M(\theta^{(k)}),\\
    \alpha^{(k+1)}
    &=\alpha^{(k)}
    -\eta_\alpha^{(k)}P_Lq^{(k)},
\end{aligned}
\label{eq:parameter_update_law}
\end{equation}
where \(\eta_A^{(k)},\eta_b^{(k)},
\eta_\alpha^{(k)}>0\) are the learning rates.

The induced update of the layer-wise allocation is
\[
    \gamma_i^{(k+1)}
    =
    \gamma_i^{(k)}
    \exp\left(
        -\eta_\alpha^{(k)}
        (q_i^{(k)}-\bar{q}^{(k)})
    \right),
\]
where \(\bar{q}^{(k)}=L^{-1}\sum_{j=1}^{L}q_j^{(k)}\).
Thus, the Lipschitz budget is adaptively redistributed
among the layers according to the sensitivity of the
control objective to their weight scales.

By construction,
\(\prod_{i=1}^{L}\gamma_i^{(k)}=\Gamma_d\)
for every \(k\geq0\), independently of the optimizer.
Consequently, all intermediate neural corrections
satisfy the conditions of
Corollary~\ref{cor:stability_during_learning}.
The stability certificate is independent of the
differentiability of the parameterization and the
convergence of the optimization algorithm.

% ------------------------------------------------------------
% TIME-VARYING PARAMETER UPDATES
% ------------------------------------------------------------

\begin{remark}
\label{rem:online_learning}
The common Lyapunov certificate
\eqref{eq:common_lyapunov_certificate}
also permits time-varying parameter updates.
For a measurable parameter trajectory \(\theta(t)\)
such that the closed-loop system
\(\dot{x}=f_b(x)+g(x)\pi_{\theta(t)}(x)\)
admits Carath\'eodory solutions, one has
\(\dot{V}(x(t))\leq-(1-\rho)a_V(x(t))\)
almost everywhere.
Hence, uniform global asymptotic stability is preserved
independently of the parameter variation rate.
This result concerns continuous-time state feedback
and does not directly establish stability under
sampled-data implementation.
\end{remark}

% ------------------------------------------------------------
% OPTIONAL ALLOCATION REGULARIZATION
% ------------------------------------------------------------

Although the total multiplicative budget remains
invariant, individual allocation variables may become
arbitrarily large or small. To discourage excessively
unbalanced allocations, one may optionally use the
regularized objective
\(J_{\mathrm{reg}}(\theta)
=J_M(\theta)+\frac{\lambda_\alpha}{2}
\|P_L\alpha\|^2\), where \(\lambda_\alpha\geq0\).
This modification does not affect the stability
guarantees established above.

% ------------------------------------------------------------
% OVERALL LEARNING ALGORITHM
% ------------------------------------------------------------

The complete two-stage learning procedure is summarized
in Algorithm~\ref{alg:proposed_learning}.
The nominal controller, Lyapunov function, and
Lipschitz budget are determined offline and remain fixed
throughout training, while the free weight matrices,
biases, and allocation parameters are jointly optimized.

\begin{algorithm}[t]
\caption{Direct parameterization with stability-guaranteed
neural learning}
\label{alg:proposed_learning}
\begin{algorithmic}[1]

\REQUIRE System dynamics \(f,g\), nominal controller
\(u_b\), Lyapunov function \(V\), design factor
\(\rho\in(0,1)\), network depth \(L\),
initial-state distribution \(\mathcal{D}\),
cost matrices \(Q,R\), horizon \(T\),
and iteration number \(K\).

\ENSURE Stability-certified controller
\(u=u_b(x)+\pi_{\theta^{(K)}}(x)\)
with \(\Lip(\pi_{\theta^{(K)}})\leq\Gamma_d\).

\STATE \textbf{Stage 1: Offline Lipschitz certification.}

\STATE Construct the nominal dynamics
\(f_b(x)=f(x)+g(x)u_b(x)\).

\STATE Compute \(\Gamma^\star\) using
\eqref{eq:semi_infinite_optimization}.

\STATE Set \(\Gamma_d=\rho\Gamma^\star\).

\STATE \textbf{Stage 2: Unconstrained neural learning.}

\STATE Initialize \(A_i^{(0)},b_i^{(0)}\)
and \(\alpha^{(0)}\in\R^L\).

\FOR{\(k=0,\ldots,K-1\)}

    \STATE Sample initial conditions
    \(\{x_{0,j}\}_{j=1}^{M}\) from \(\mathcal{D}\).

    \STATE Compute
    \(\gamma_i^{(k)}
    =\Gamma_d^{1/L}
    e^{\alpha_i^{(k)}-\bar{\alpha}^{(k)}}\).

    \STATE Construct
    \(W_i^{(k)}
    =\gamma_i^{(k)}A_i^{(k)}
    /\max\{1,\|A_i^{(k)}\|_2\}\).

    \STATE Define
    \(\pi_{\theta^{(k)}}(x)
    =N_{\theta^{(k)}}(x)-N_{\theta^{(k)}}(0)\).

    \STATE Generate closed-loop trajectories using
    \(u=u_b(x)+\pi_{\theta^{(k)}}(x)\).

    \STATE Evaluate \(J_M(\theta^{(k)})\) using
    \eqref{eq:empirical_control_objective}.

    \STATE Compute gradients with respect to
    \(A_i,b_i,\alpha_i\).

    \STATE Update \(\theta^{(k+1)}\) using
    \eqref{eq:parameter_update_law}
    or another unconstrained optimizer.

\ENDFOR

\STATE Reconstruct the network using \(\theta^{(K)}\).

\RETURN \(u(x)=u_b(x)+\pi_{\theta^{(K)}}(x)\).

\end{algorithmic}
\end{algorithm}

% ------------------------------------------------------------
% NUMERICAL IMPLEMENTATION
% ------------------------------------------------------------

\begin{remark}
\label{rem:numerical_spectral_norm}
The theoretical guarantees require the exact spectral
norm \(\|A_i\|_2\) or a certified upper bound
\(\widehat{r}_i\geq\|A_i\|_2\).
Replacing the exact norm by \(\widehat{r}_i\) in
\eqref{eq:direct_weight_parameterization}
preserves the Lipschitz guarantee, although surjectivity
need not be retained. An underestimated spectral norm
may violate the prescribed Lipschitz budget.
\end{remark}

\begin{remark}
Unlike the approach developed in
\citep{junnarkar2026dissipativity}, which exploits the
interconnection structure between a linear system and
nonlinear or uncertain components to establish dissipativity
conditions, the proposed method can be applied directly
to nonlinear control-affine systems without requiring
the dynamics to be transformed into a particular
interconnection structure. Furthermore, the proposed
method avoids repeatedly solving constrained optimization
problems during training, as required in projection-based
policy learning
\citep{gu2022recurrent,junnarkar2022ren,
junnarkar2026dissipativity}
and ADMM-based neural network training
\citep{pauli2022training,pauli2022semidefinite}.
While recurrent equilibrium networks (RENs) focus on
the direct parameterization of dynamic neural networks
with prescribed contraction and robustness guarantees
\citep{revay2024ren,barbara2025r2dn},
the present work enables the automatic allocation of
Lipschitz bounds among individual network layers
according to the control objective. These features
provide greater flexibility in nonlinear system modeling,
enlarge the feasible weight space compared with fixed
layer-wise allocation, and simplify the training process,
while preserving global asymptotic stability of the
closed-loop system under the established conditions.
\end{remark}

\section{Simulation}
\label{Simulation}
\subsection{Simulation Setup}

Consider the nonlinear control-affine system
\begin{equation}
\begin{aligned}
    \dot{x}_1={}&2x_1+0.5\tanh(x_1)
    +x_2\sin(x_3)\\
    &+x_2x_3^2+(1+\sin^2(x_1))u_1,\\
    \dot{x}_2={}&1.5x_2+0.3\tanh(x_2)
    -x_1\sin(x_3)\\
    &+x_3\cos(x_1)+(1+\cos^2(x_2))u_2,\\
    \dot{x}_3={}&x_3+0.2\tanh(x_3)-x_1x_2x_3\\
    &-x_2\cos(x_1)+(1+\sin^2(x_3))u_3,
\end{aligned}
\label{eq:three_dimensional_nonlinear_system}
\end{equation}
where \(x\in\R^3\) and \(u\in\R^3\). Choosing the
Lyapunov function \(V(x)=\frac{1}{2}x^\top x\),
the open-loop dynamics satisfy \(\dot V(x)\geq 2V(x)\).
The nominal stabilizing feedback is selected as
\[
    u_b(x)=-g^{-1}(x)
    \left[(D+CI_3)x+H\tanh(x)\right],
\]
where
\[
\begin{aligned}
    D&=\operatorname{diag}(2,1.5,1),\\
    H&=\operatorname{diag}(0.5,0.3,0.2),\quad C=0.4.
\end{aligned}
\]
Consequently, \(\nabla V(x)^\top f_b(x)=-C\|x\|_2^2\).
Since \(\|g(x)\|_2\leq 2\), with equality in the
Lipschitz-margin ratio attained at \(x=[0,\pi,0]^\top\),
\eqref{eq:semi_infinite_optimization} yields
\(\Gamma^\star=C/2=0.2\). With \(\rho=0.95\), the
prescribed Lipschitz budget is \(\Gamma_d=0.19\).

The neural controller employs a fully connected
feedforward architecture with \(32\) hidden layers of
\(32\) neurons each, i.e.,
\[
    3\text{-}
    \underbrace{32\text{-}\cdots\text{-}32}
    _{32\text{ hidden layers}}
    \text{-}3,
\]
with hyperbolic tangent activations in the hidden
layers and a linear output layer. The weight matrices
are parameterized according to
\eqref{eq:direct_weight_parameterization}, with
\(L=33\) and \(\alpha^{(0)}=0\).
Near-identity initialization is employed for square
weight matrices and orthogonal initialization for
rectangular weight matrices, with
\(\|A_i^{(0)}\|_2=0.99\) and zero initial biases.

The training objective is specified by
\eqref{eq:empirical_control_objective}, with
\(Q=I_3\), \(R=0.1I_3\), and \(T=3\)~s.
A total of \(M=32\) initial conditions are randomly
selected without replacement from
\(\mathcal{X}_{\mathrm{train}}=\{-3,-1,1,3\}^3\).
Independent validation and test sets of \(64\) and
\(128\) initial conditions, respectively, are uniformly
sampled from \([-3,3]^3\).

The closed-loop trajectories are integrated using
the fourth-order Runge--Kutta method with a step size
of \(\Delta t=0.1\)~s during training.
The network is trained for at most \(300\) epochs
using the Adam optimizer with a learning rate of
\(10^{-3}\) and an early-stopping patience of \(50\)
epochs. The parameters yielding the lowest validation
cost are retained. All spectral norms are computed
via singular value decomposition, and the gradients
are evaluated by automatic differentiation through
the closed-loop trajectories. The final performance
is evaluated over \(T_f=100\)~s with an integration
step size of \(0.05\)~s.

\subsection{Simulation Results}

Four control strategies are considered for comparison:
the nominal stabilizing feedback (Nominal), neural
feedback with fixed uniform Lipschitz allocation
(Fixed allocation), neural feedback with the proposed
learnable Lipschitz allocation (Proposed), and
unconstrained neural feedback (Vanilla NN).
All neural controllers employ the same network architecture
and identical initial realized weights.

% ============================================================
% Figure 1: Open-loop and closed-loop responses
% ============================================================

% ============================================================
% Figure 1: Open-loop and closed-loop responses
% ============================================================

\begin{figure}[H]
    \centering
    \scalebox{1}[1.0]{%
        \includegraphics[width=\columnwidth]
        {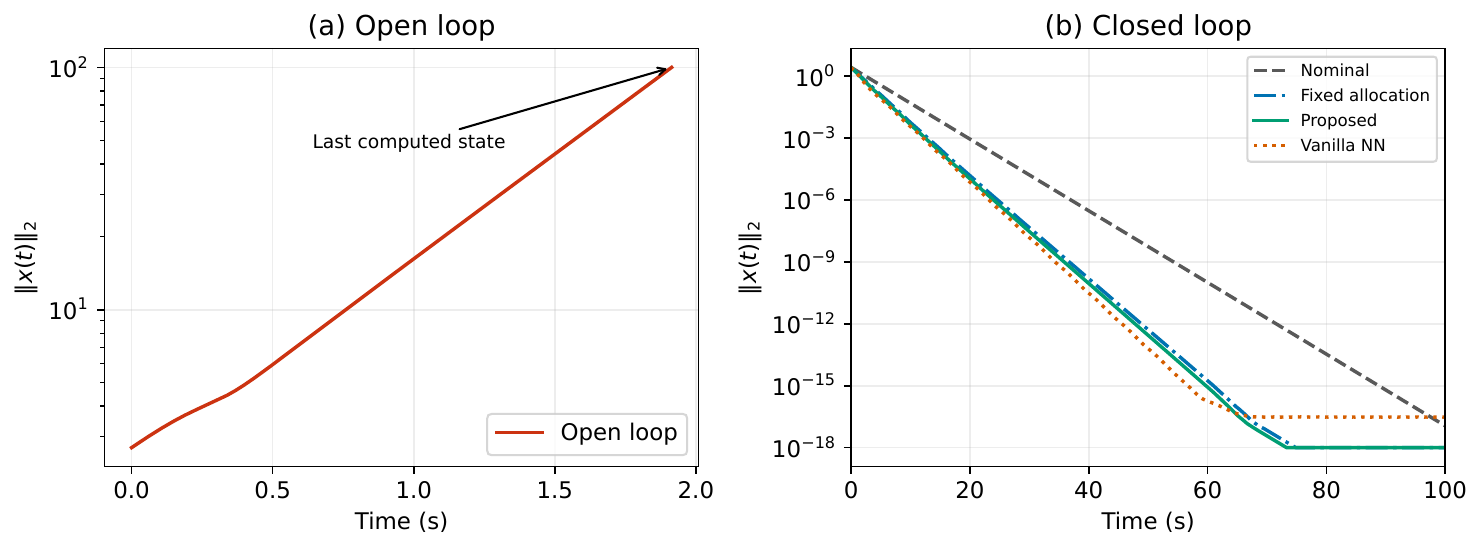}%
    }
    \caption{Open-loop instability and closed-loop
    state convergence under different control strategies.}
    \label{fig:open_closed_loop}
\end{figure}

% ============================================================
% Figure 2: State and control responses (double column)
% ============================================================

\begin{figure*}[!t]
    \centering
    \scalebox{1}[1.0]{%
        \includegraphics[width=\textwidth]
        {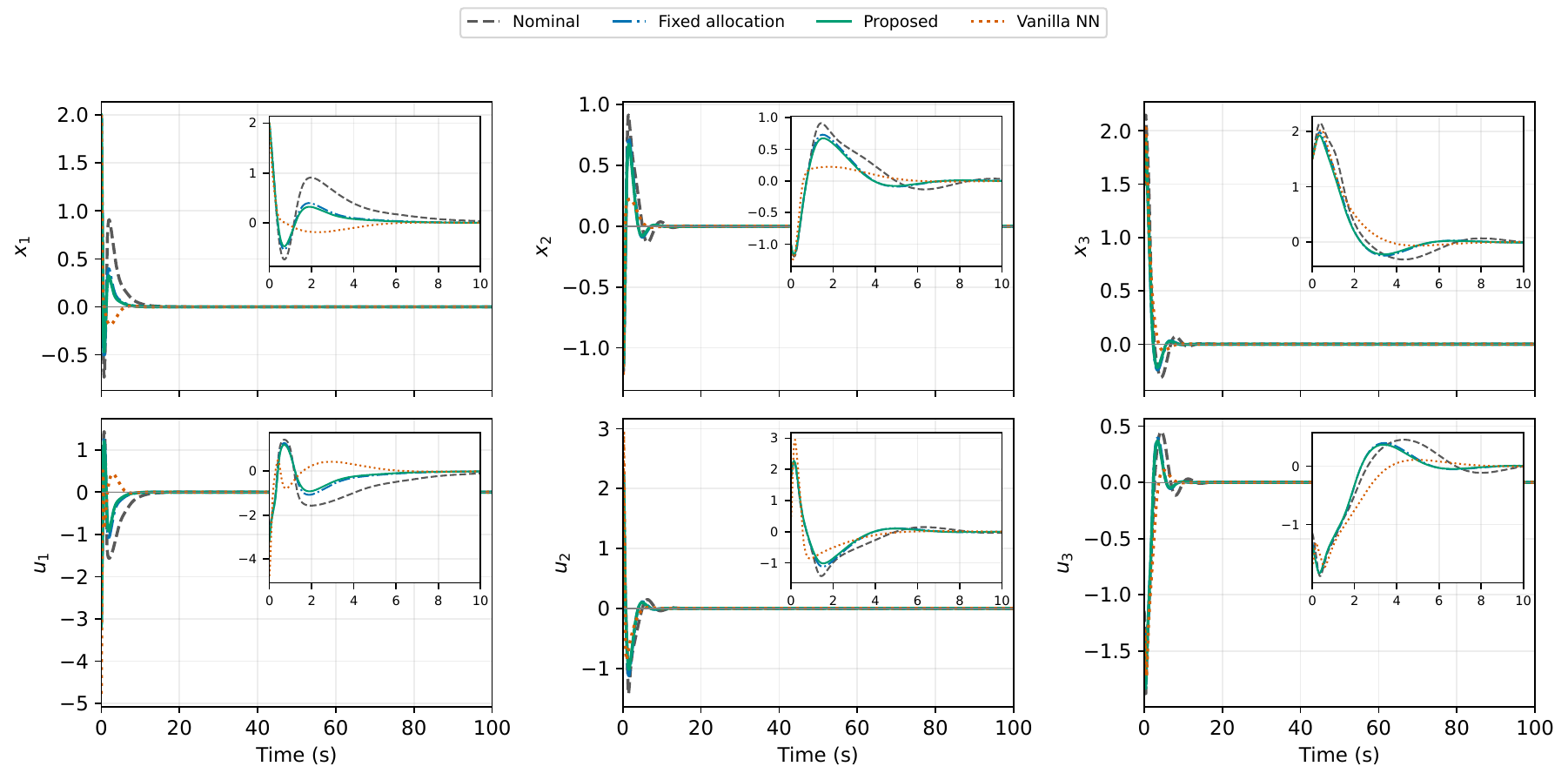}%
    }
    \caption{Closed-loop state responses and corresponding
    control inputs under different control strategies.
    The insets illustrate the transient responses over
    the first \(10\)~s.}
    \label{fig:state_input_responses}
\end{figure*}

% ============================================================
% Figure 3: Learning performance
% ============================================================

\begin{figure}[H]
    \centering
    \scalebox{1}[1.3]{%
        \includegraphics[width=\columnwidth]
        {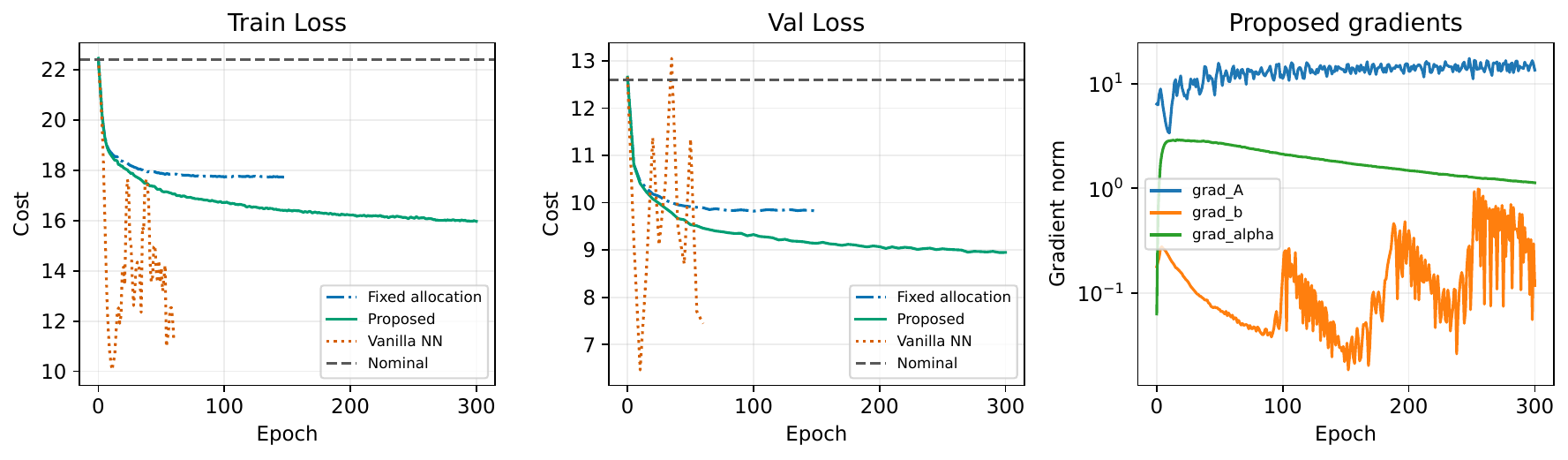}%
    }
    \caption{Evolution of training and validation costs
    and gradient norms of the proposed neural controller.}
    \label{fig:learning_performance}
\end{figure}

% ============================================================
% Figure 4: Parameter evolution
% ============================================================

\begin{figure}[H]
    \centering
    \scalebox{1}[1.0]{%
        \includegraphics[width=\columnwidth]
        {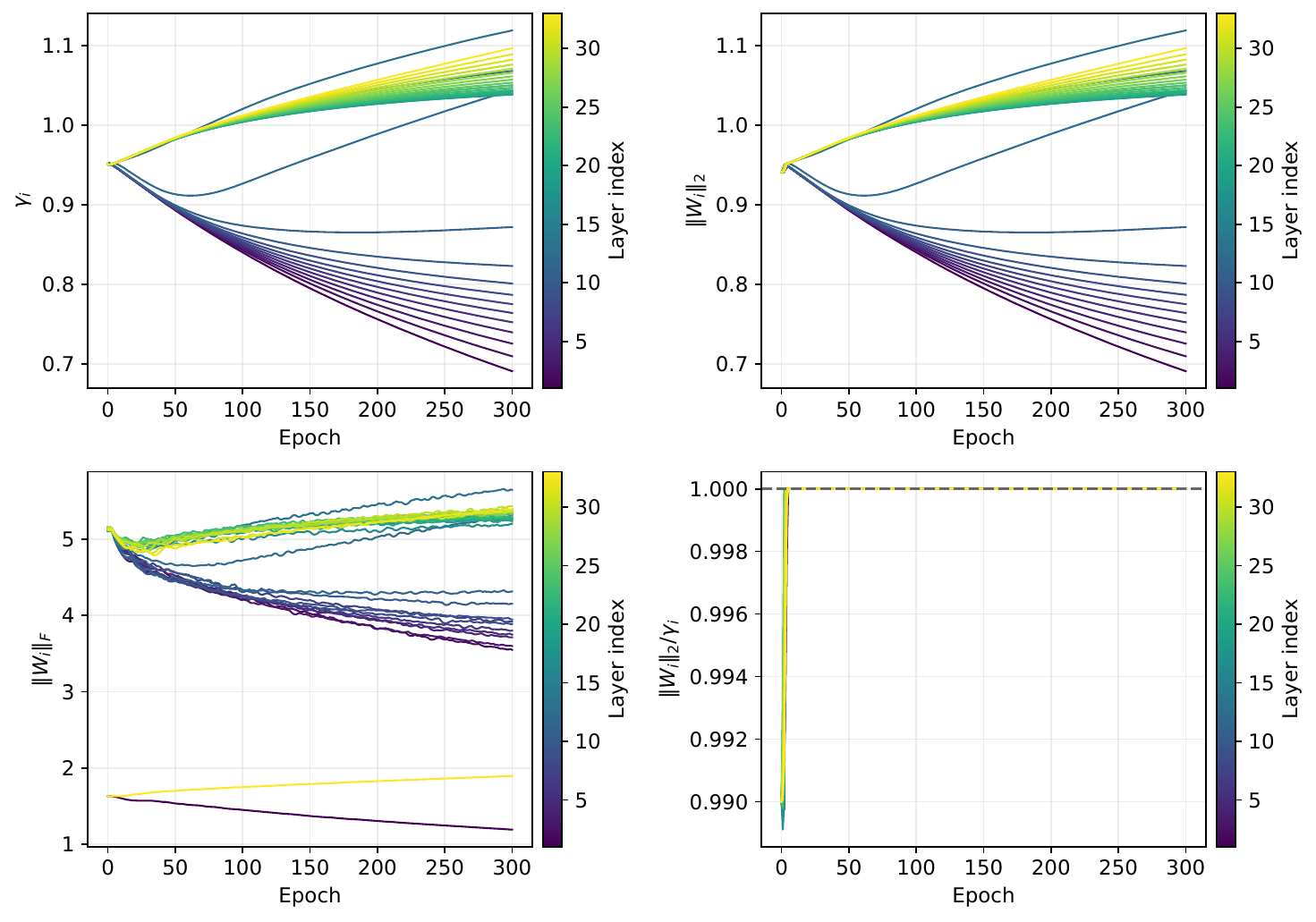}%
    }
    \caption{Evolution of layer-wise Lipschitz allocations
    \(\gamma_i\), spectral norms \(\|W_i\|_2\),
    Frobenius norms \(\|W_i\|_F\), and normalized
    budget utilization \(\|W_i\|_2/\gamma_i\).}
    \label{fig:parameter_evolution}
\end{figure}

% ============================================================
% Figure 5: Stability certification
% ============================================================

\begin{figure}[H]
    \centering
    \scalebox{1}[1.0]{%
        \includegraphics[width=\columnwidth]
        {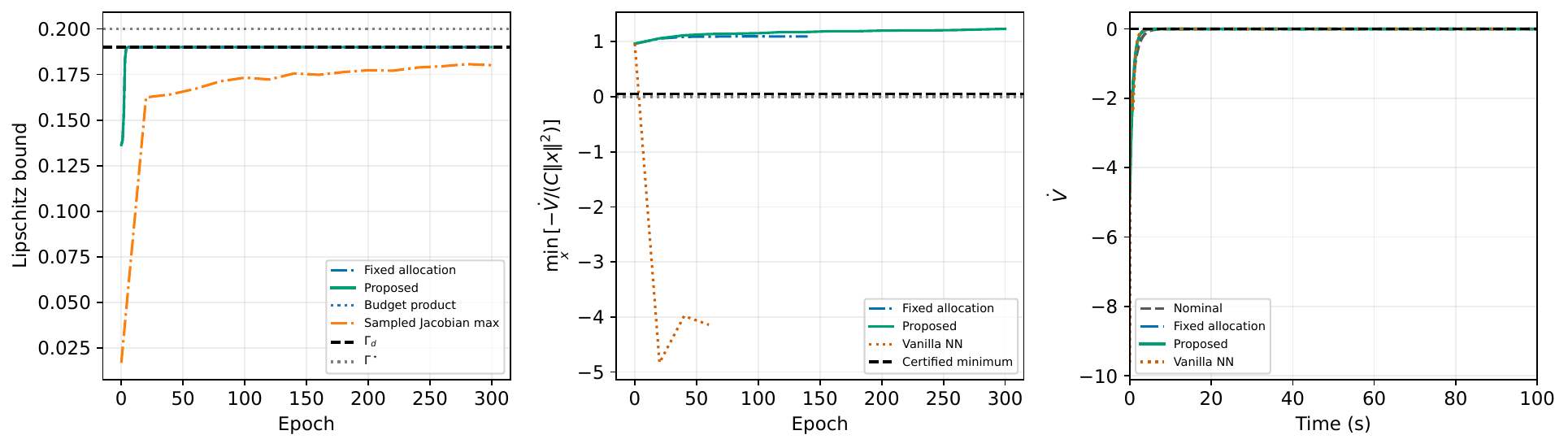}%
    }
    \caption{Lipschitz bounds and minimum sampled
    normalized Lyapunov dissipation throughout learning,
    and Lyapunov derivatives along the closed-loop
    trajectories.}
    \label{fig:stability_certification}
\end{figure}

% ============================================================
% Figure 6: Generalization
% ============================================================

\begin{figure}[H]
    \centering
    \scalebox{1}[1.2]{%
        \includegraphics[width=\columnwidth]
        {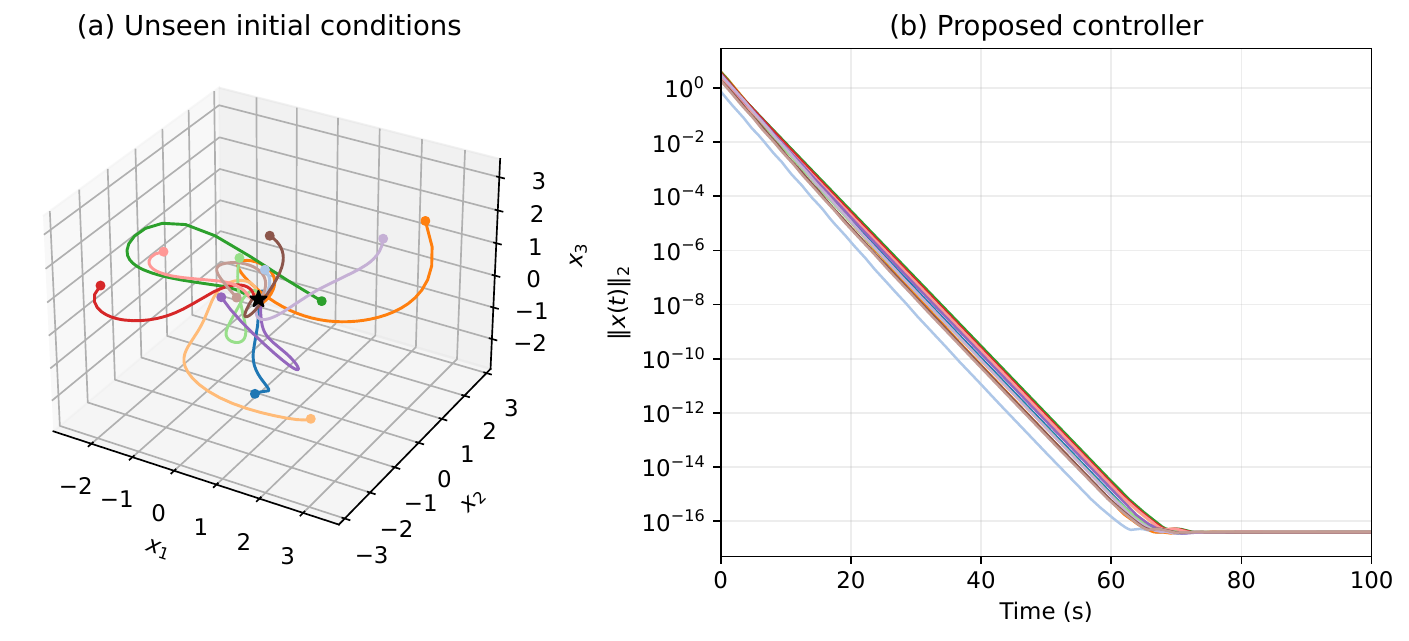}%
    }
    \caption{Closed-loop state trajectories and
    corresponding state norms under the proposed
    neural controller for unseen initial conditions.}
    \label{fig:generalization}
\end{figure}

% ============================================================
% Figure 7: Comparative evaluation
% ============================================================

\begin{figure}[H]
    \centering
    \scalebox{1}[1.2]{%
        \includegraphics[width=\columnwidth]
        {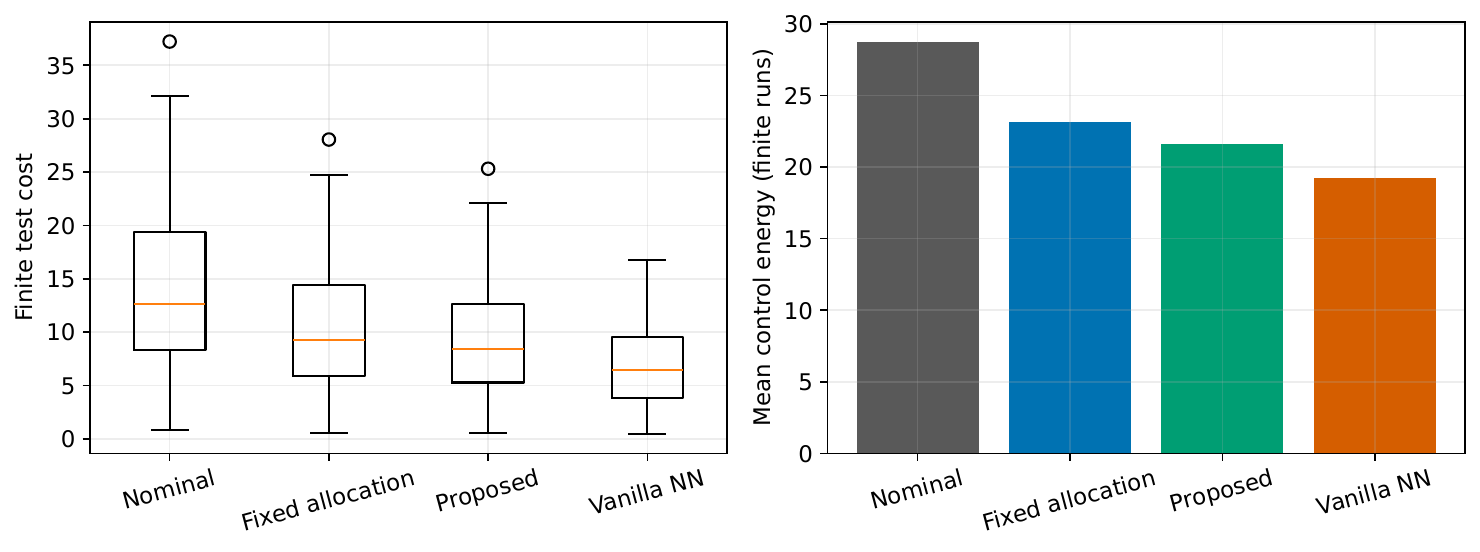}%
    }
    \caption{Comparison of test cost distributions
    and mean control energy under different
    control strategies.}
    \label{fig:comparative_evaluation}
\end{figure}

\begin{table}[H]
    \centering
    \caption{Quantitative comparison of control strategies.}
    \label{tab:performance_comparison}
    \renewcommand{\arraystretch}{1.15}
    \setlength{\tabcolsep}{4pt}
    \resizebox{\columnwidth}{!}{%
    \begin{tabular}{lcccc}
        \toprule
        \textbf{Metric}
        & \textbf{Nominal}
        & \textbf{Fixed}
        & \textbf{Proposed}
        & \textbf{Vanilla NN}\\
        \midrule
        Training cost
        & 22.46 & 17.7 & 16.0 & --\\

        Validation cost
        & 12.65 & 9.8 & 8.95 & --\\

        Median test cost
        & 12.6 & 9.2 & 8.4 & 6.4\\

        Mean control energy
        & 28.7 & 23.1 & 21.6 & 19.2\\

        Cost reduction (\%)
        & -- & 27.0 & 33.3 & 49.2\\

        Energy reduction (\%)
        & -- & 19.5 & 24.7 & 33.1\\

        Certified Lipschitz bound
        & -- & 0.19 & 0.19 & --\\

        Learnable allocation
        & -- & No & Yes & No\\

        Stability throughout learning
        & -- & Yes & Yes & No\\
        \bottomrule
    \end{tabular}%
    }
\end{table}

Figures~\ref{fig:open_closed_loop} and
\ref{fig:state_input_responses} illustrate the open-loop
instability and closed-loop responses under different control
strategies. Although all controllers stabilize the system
in the considered simulations, the proposed neural correction
improves closed-loop performance while preserving the
prescribed stability certificate.

As shown in Fig.~\ref{fig:learning_performance}, the reduction
in both training and validation costs demonstrates the
effectiveness of the unconstrained learning formulation.

Figure~\ref{fig:parameter_evolution} provides numerical
evidence of the proposed learnable Lipschitz allocation.
Starting from the uniform allocation
\(\gamma_i^{(0)}=\Gamma_d^{1/L}\approx 0.951\),
the individual bounds evolve differently and span
approximately \(0.69\)--\(1.12\) after training, while
their product remains invariant, i.e.,
\(\prod_{i=1}^{L}\gamma_i=\Gamma_d=0.19\).
Moreover, the normalized utilization
\(\|W_i\|_2/\gamma_i\) rapidly approaches unity without
exceeding the prescribed limit, consistently with the
direct parameterization. The continued evolution of
\(\|W_i\|_F\) further indicates that the weight matrices
retain substantial adaptation flexibility even when their
spectral norm constraints are active.

Figure~\ref{fig:stability_certification} numerically
corroborates the theoretical guarantees. In particular,
the parameterized network maintains
\(\operatorname{Lip}(\pi_\theta)
\leq\prod_{i=1}^{L}\|W_i\|_2
\leq\Gamma_d\)
throughout learning, while the sampled Lyapunov dissipation
is consistent with the theoretical bound
\(\dot V(x,\theta)\leq-0.02\|x\|^2\).
The convergence from unseen initial conditions in
Fig.~\ref{fig:generalization} further illustrates the
generalization capability of the certified controller.

The quantitative results in
Fig.~\ref{fig:comparative_evaluation} and
Table~\ref{tab:performance_comparison} show that the proposed
method reduces the median test cost and mean control energy
by \(33.3\%\) and \(24.7\%\), respectively, relative to
the nominal controller. Compared with the fixed-allocation
strategy, it achieves further reductions of \(8.7\%\) in
median test cost and \(6.5\%\) in mean control energy under
the same certified Lipschitz budget. These improvements
highlight the benefit of enlarging the admissible weight
space through learnable allocation without relaxing
the stability certificate.

Although the vanilla neural controller achieves lower
empirical costs, it lacks a comparable stability guarantee.
The proposed framework therefore provides a principled
trade-off between performance optimization and certified
closed-loop stability, with the latter preserved independently
of the convergence of the learning algorithm.

\section{Conclusion and Discussion}
This paper develops a novel learning algorithm that integrates deep neural networks into a baseline controller to improve control performance. The central principle of the proposed approach is to regulate the Lipschitz constant of the neural network by expressing its weights as specially designed functions through direct parameterization, inspired by the work in \citep{revay2024ren,wang2023direct,wang2024monotone,
barbara2025r2dn,pauli2026lipkernel,manchester2026review}, and related research directions within the computer science community. Throughout the training process, the network parameters are allowed to evolve without violating the prescribed Lipschitz bound, thereby preserving closed-loop stability. Unlike existing approaches that require solving semidefinite programming (SDP) problems to certify the 1-Lipschitz property of neural networks, employ spectral normalization with fixed layer-wise Lipschitz allocations, or rely on specialized network architectures, such as sandwich layers, to enforce Lipschitz properties, the proposed approach explicitly designs the training process to enable the automatic allocation of layer-wise Lipschitz constants. The theoretical analysis establishes the validity of the proposed technique, while the numerical results corroborate the theoretical findings.
Nevertheless, since the network parameters are no longer allowed to evolve freely over the parameter manifold, the approximation capability of the resulting neural network may be inferior to that of an unconstrained network. It should, however, be emphasized that the neural network is incorporated solely to improve control performance, whereas closed-loop stability remains the foremost design priority.

\FloatBarrier
\bibliographystyle{elsarticle-harv}
\bibliography{references}

@inproceedings{wang2023direct,
 author={Wang, Ruigang and Manchester, Ian R.},
 title={Direct Parameterization of {Lipschitz}-Bounded Deep Networks},
 booktitle={Proceedings of the 40th International Conference on Machine Learning},
 series={Proceedings of Machine Learning Research}, volume={202}, pages={36093--36110}, year={2023},
 url={https://proceedings.mlr.press/v202/wang23v.html}
}

@inproceedings{wang2024monotone,
 author={Wang, Ruigang and Dvijotham, Krishnamurthy Dj and Manchester, Ian R.},
 title={Monotone, {Bi-Lipschitz}, and {Polyak--\L{}ojasiewicz} Networks},
 booktitle={Proceedings of the 41st International Conference on Machine Learning},
 series={Proceedings of Machine Learning Research}, volume={235}, pages={50379--50399}, year={2024},
 url={https://proceedings.mlr.press/v235/wang24p.html}
}

@article{revay2024ren,
 author={Revay, Max and Wang, Ruigang and Manchester, Ian R.},
 title={Recurrent Equilibrium Networks: Flexible Dynamic Models With Guaranteed Stability and Robustness},
 journal={IEEE Transactions on Automatic Control}, year={2024},
 url={https://arxiv.org/abs/2104.05942}
}

@misc{revay2020lben,
 author={Revay, Max and Wang, Ruigang and Manchester, Ian R.}, title={{Lipschitz} Bounded Equilibrium Networks},
 year={2020}, eprint={2010.01732}, archivePrefix={arXiv}, note={Preprint}, url={https://arxiv.org/abs/2010.01732}
}

@inproceedings{revay2020contracting,
 author={Revay, Max and Manchester, Ian R.}, title={Contracting Implicit Recurrent Neural Networks: Stable Models with Improved Trainability},
 booktitle={Proceedings of the 2nd Conference on Learning for Dynamics and Control}, series={Proceedings of Machine Learning Research}, volume={120}, pages={393--403}, year={2020}, url={https://proceedings.mlr.press/v120/revay20a.html}
}

@misc{wang2021yoularen,
 author={Wang, Ruigang and Manchester, Ian R.}, title={{Youla-REN}: Learning Nonlinear Feedback Policies with Robust Stability Guarantees},
 year={2021}, eprint={2112.01253}, archivePrefix={arXiv}, note={Preprint; conference version published in 2022}, url={https://arxiv.org/abs/2112.01253}
}

@misc{barbara2023contracting,
 author={Barbara, Nicholas H. and Wang, Ruigang and Manchester, Ian R.}, title={Learning Over Contracting and {Lipschitz} Closed-Loops for Partially-Observed Nonlinear Systems}, year={2023}, eprint={2304.06193}, archivePrefix={arXiv}, note={Extended preprint}, url={https://arxiv.org/abs/2304.06193}
}

@misc{barbara2024robustrl,
 author={Barbara, Nicholas H. and Wang, Ruigang and Manchester, Ian R.}, title={On Robust Reinforcement Learning with {Lipschitz}-Bounded Policy Networks}, year={2024}, eprint={2405.11432}, archivePrefix={arXiv}, url={https://arxiv.org/abs/2405.11432}
}

@misc{barbara2025r2dn,
 author={Barbara, Nicholas H. and Wang, Ruigang and Manchester, Ian R.}, title={{R2DN}: Scalable Parameterization of Contracting and {Lipschitz} Recurrent Deep Networks}, year={2025}, eprint={2504.01250}, archivePrefix={arXiv}, note={Preprint}, url={https://arxiv.org/abs/2504.01250}
}

@misc{barbara2025react,
 author={Barbara, Nicholas H. and Wang, Ruigang and Megretski, Alexandre and Manchester, Ian R.}, title={React to Surprises: Stable-by-Design Neural Feedback Control and the {Youla-REN}}, year={2025}, eprint={2506.01226}, archivePrefix={arXiv}, note={Preprint}, url={https://arxiv.org/abs/2506.01226}
}

@article{manchester2026review,
 author={Manchester, Ian R. and Wang, Ruigang and Barbara, Nicholas H.}, title={Neural Networks in the Loop: Learning with Stability and Robustness Guarantees}, journal={Annual Review of Control, Robotics, and Autonomous Systems}, year={2026}, doi={10.1146/annurev-control-022624-032459}
}

@misc{liu2026goal,
 author={Liu, Dechuan and Wang, Ruigang and Manchester, Ian R.}, title={Goal-Conditioned Neural {ODEs} with Guaranteed Safety and Stability for Learning-Based All-Pairs Motion Planning}, year={2026}, eprint={2604.02821}, archivePrefix={arXiv}, note={Preprint}, url={https://arxiv.org/abs/2604.02821}
}

@article{pauli2022training,
 author={Pauli, Patricia and Koch, Anne and Berberich, Julian and Kohler, Paul and Allg{\"o}wer, Frank}, title={Training Robust Neural Networks Using {Lipschitz} Bounds}, journal={IEEE Control Systems Letters}, volume={6}, pages={121--126}, year={2022}, doi={10.1109/LCSYS.2021.3050444}
}

@inproceedings{pauli2022semidefinite,
 author={Pauli, Patricia and Funcke, Niklas and Gramlich, Dennis and Msalmi, Mohamed Amine and Allg{\"o}wer, Frank}, title={Neural Network Training under Semidefinite Constraints}, booktitle={2022 IEEE 61st Conference on Decision and Control}, pages={2731--2736}, year={2022}, doi={10.1109/CDC51059.2022.9992331}
}

@inproceedings{pauli2023estimation,
 author={Pauli, Patricia and Gramlich, Dennis and Allg{\"o}wer, Frank}, title={{Lipschitz} Constant Estimation for {1D} Convolutional Neural Networks}, booktitle={Proceedings of the 5th Annual Learning for Dynamics and Control Conference}, series={Proceedings of Machine Learning Research}, volume={211}, pages={1321--1332}, year={2023}, url={https://proceedings.mlr.press/v211/pauli23a.html}
}

@misc{pauli2024general,
 author={Pauli, Patricia and Gramlich, Dennis and Allg{\"o}wer, Frank}, title={{Lipschitz} Constant Estimation for General Neural Network Architectures Using Control Tools}, year={2024}, eprint={2405.01125}, archivePrefix={arXiv}, note={Preprint}, url={https://arxiv.org/abs/2405.01125}
}

@article{pauli2026lipkernel,
 author={Pauli, Patricia and Wang, Ruigang and Manchester, Ian R. and Allg{\"o}wer, Frank}, title={{LipKernel}: {Lipschitz}-Bounded Convolutional Neural Networks via Dissipative Layers}, journal={Automatica}, year={2026}, url={https://www.sciencedirect.com/science/article/pii/S0005109826001433}
}

@inproceedings{drummond2022bounding,
 author={Drummond, Ross and Duncan, Stephen and Turner, Mathew and Pauli, Patricia and Allg{\"o}wer, Frank}, title={Bounding the Difference between Model Predictive Control and Neural Networks}, booktitle={Learning for Dynamics and Control Conference}, pages={817--829}, year={2022}, publisher={PMLR}
}

@article{hertneck2018learning,
 author={Hertneck, Michael and K{\"o}hler, Johannes and Trimpe, Sebastian and Allg{\"o}wer, Frank}, title={Learning an Approximate Model Predictive Controller with Guarantees}, journal={IEEE Control Systems Letters}, year={2018}, doi={10.1109/LCSYS.2018.2843682}
}

@article{yin2022stability,
 author={Yin, He and Seiler, Peter and Arcak, Murat}, title={Stability Analysis Using Quadratic Constraints for Systems With Neural Network Controllers}, journal={IEEE Transactions on Automatic Control}, volume={67}, number={4}, year={2022}, doi={10.1109/TAC.2021.3069388}
}

@misc{yin2021imitation,
 author={Yin, He and Seiler, Peter and Jin, Ming and Arcak, Murat}, title={Imitation Learning with Stability and Safety Guarantees}, year={2021}, eprint={2012.09293}, archivePrefix={arXiv}, url={https://arxiv.org/abs/2012.09293}
}

@inproceedings{gu2022recurrent,
 author={Gu, Fangda and Yin, He and El Ghaoui, Laurent and Arcak, Murat and Seiler, Peter J. and Jin, Ming}, title={Recurrent Neural Network Controllers Synthesis with Stability Guarantees for Partially Observed Systems}, booktitle={Proceedings of the AAAI Conference on Artificial Intelligence}, year={2022}, url={https://mlanthology.org/aaai/2022/gu2022aaai-recurrent/}
}

@misc{junnarkar2022ren,
 author={Junnarkar, Neelay and Yin, He and Gu, Fangda and Arcak, Murat and Seiler, Peter}, title={Synthesis of Stabilizing Recurrent Equilibrium Network Controllers}, year={2022}, eprint={2204.00122}, archivePrefix={arXiv}, url={https://arxiv.org/abs/2204.00122}
}

@misc{junnarkar2024margins,
 author={Junnarkar, Neelay and Arcak, Murat and Seiler, Peter}, title={Stability Margins of Neural Network Controllers}, year={2024}, eprint={2409.09184}, archivePrefix={arXiv}, note={Preprint}, url={https://arxiv.org/abs/2409.09184}
}

@article{junnarkar2026dissipativity,
 author={Junnarkar, Neelay and Arcak, Murat and Seiler, Peter}, title={Synthesizing Neural Network Controllers with Closed-Loop Dissipativity Guarantees}, journal={Automatica}, year={2026}, url={https://www.sciencedirect.com/science/article/pii/S0005109826003699}
}

@inproceedings{miyato2018spectral,
 author={Miyato, Takeru and Kataoka, Toshiki and Koyama, Masanori and Yoshida, Yuichi}, title={Spectral Normalization for Generative Adversarial Networks}, booktitle={International Conference on Learning Representations}, year={2018}, url={https://arxiv.org/abs/1802.05957}
}

@inproceedings{anil2019sorting,
 author={Anil, Cem and Lucas, James and Grosse, Roger}, title={Sorting Out {Lipschitz} Function Approximation}, booktitle={Proceedings of the 36th International Conference on Machine Learning}, series={Proceedings of Machine Learning Research}, volume={97}, pages={291--301}, year={2019}, url={https://proceedings.mlr.press/v97/anil19a.html}
}

@inproceedings{virmaux2018lipschitz,
 author={Virmaux, Aladin and Scaman, Kevin}, title={{Lipschitz} Regularity of Deep Neural Networks: Analysis and Efficient Estimation}, booktitle={Advances in Neural Information Processing Systems}, volume={31}, year={2018}, url={https://proceedings.neurips.cc/paper_files/paper/2018/hash/d54e99a6c03704e95e6965532dec148b-Abstract.html}
}

@inproceedings{fazlyab2019efficient,
 author={Fazlyab, Mahyar and Robey, Alexander and Hassani, Hamed and Morari, Manfred and Pappas, George J.}, title={Efficient and Accurate Estimation of {Lipschitz} Constants for Deep Neural Networks}, booktitle={Advances in Neural Information Processing Systems}, volume={32}, pages={11423--11434}, year={2019}, url={https://arxiv.org/abs/1906.04893}
}

@article{gouk2021regularisation,
 author={Gouk, Henry and Frank, Eibe and Pfahringer, Bernhard and Cree, Michael J.}, title={Regularisation of Neural Networks by Enforcing {Lipschitz} Continuity}, journal={Machine Learning}, year={2021}, doi={10.1007/s10994-020-05929-w}
}

@inproceedings{tanielian2021groupsort,
 author={Tanielian, Ugo and Biau, G{\'e}rard}, title={Approximating {Lipschitz} Continuous Functions with {GroupSort} Neural Networks}, booktitle={Proceedings of the 24th International Conference on Artificial Intelligence and Statistics}, series={Proceedings of Machine Learning Research}, volume={130}, pages={442--450}, year={2021}, url={https://proceedings.mlr.press/v130/tanielian21a.html}
}

@misc{furieri2022sls,
 author={Furieri, Luca and Galimberti, Clara Luc{\'i}a and Ferrari-Trecate, Giancarlo}, title={Neural System Level Synthesis: Learning over All Stabilizing Policies for Nonlinear Systems}, year={2022}, eprint={2203.11812}, archivePrefix={arXiv}, note={Preprint; conference version published in 2022}, url={https://arxiv.org/abs/2203.11812}
}

@inproceedings{furieri2022distributed,
 author={Furieri, Luca and Galimberti, Clara Luc{\'i}a and Zakwan, Muhammad and Ferrari-Trecate, Giancarlo}, title={Distributed Neural Network Control with Dependability Guarantees: A Compositional Port-Hamiltonian Approach}, booktitle={Proceedings of the 4th Annual Learning for Dynamics and Control Conference}, series={Proceedings of Machine Learning Research}, volume={168}, pages={571--583}, year={2022}, url={https://proceedings.mlr.press/v168/furieri22a.html}
}

@inproceedings{jin2018smoothness,
 author={Jin, Ming and Lavaei, Javad}, title={Control-Theoretic Analysis of Smoothness for Stability-Certified Reinforcement Learning}, booktitle={IEEE Conference on Decision and Control}, year={2018}, url={https://lavaei.ieor.berkeley.edu/RL_1_2018.pdf}
}

@article{takase2022spectral,
 author={Takase, Ryoichi and Yoshikawa, Nobuyuki and Mariyama, Toshisada and Tsuchiya, Takeshi}, title={Stability-Certified Reinforcement Learning Control via Spectral Normalization}, journal={Results in Control and Optimization}, year={2022}, url={https://www.sciencedirect.com/science/article/pii/S2666827022000846}
}

@inproceedings{berkenkamp2017safe,
 author={Berkenkamp, Felix and Turchetta, Matteo and Schoellig, Angela P. and Krause, Andreas}, title={Safe Model-Based Reinforcement Learning with Stability Guarantees}, booktitle={Advances in Neural Information Processing Systems}, volume={30}, year={2017}, url={https://proceedings.neurips.cc/paper/2017/hash/766ebcd59621e305170616ba3d3dac32-Abstract.html}
}

@book{khalil2002nonlinear, author={Khalil, Hassan K.}, title={Nonlinear Systems}, edition={3}, publisher={Prentice Hall}, year={2002}}

@book{sontag1998mathematical, author={Sontag, Eduardo D.}, title={Mathematical Control Theory: Deterministic Finite Dimensional Systems}, edition={2}, publisher={Springer}, year={1998}}

@book{boyd1994lmi, author={Boyd, Stephen and El Ghaoui, Laurent and Feron, Eric and Balakrishnan, Venkataramanan}, title={Linear Matrix Inequalities in System and Control Theory}, publisher={SIAM}, year={1994}}

@article{megretski1997iqc, author={Megretski, Alexandre and Rantzer, Anders}, title={System Analysis via Integral Quadratic Constraints}, journal={IEEE Transactions on Automatic Control}, volume={42}, number={6}, pages={819--830}, year={1997}}

@article{lohmiller1998contraction, author={Lohmiller, Winfried and Slotine, Jean-Jacques E.}, title={On Contraction Analysis for Non-linear Systems}, journal={Automatica}, volume={34}, number={6}, pages={683--696}, year={1998}}

@article{forni2014differential, author={Forni, Fulvio and Sepulchre, Rodolphe}, title={A Differential {Lyapunov} Framework for Contraction Analysis}, journal={IEEE Transactions on Automatic Control}, volume={59}, number={3}, pages={614--628}, year={2014}}

@book{bullo2024contraction, author={Bullo, Francesco}, title={Contraction Theory for Dynamical Systems}, edition={1.2}, year={2024}, publisher={Kindle Direct Publishing}, url={https://fbullo.github.io/ctds/}}

@book{sutton2018reinforcement, author={Sutton, Richard S. and Barto, Andrew G.}, title={Reinforcement Learning: An Introduction}, edition={2}, publisher={MIT Press}, year={2018}}

@inproceedings{ross2011dagger, author={Ross, Stephane and Gordon, Geoffrey and Bagnell, Drew}, title={A Reduction of Imitation Learning and Structured Prediction to No-Regret Online Learning}, booktitle={Proceedings of the Fourteenth International Conference on Artificial Intelligence and Statistics}, series={Proceedings of Machine Learning Research}, volume={15}, pages={627--635}, year={2011}}

\end{document}